\makeatletter
\AtBeginDocument{%
  \let\orig@newlabel\newlabel
  \def\newlabel#1#2{%
    \@ifundefined{r@#1}{%
      \orig@newlabel{#1}{#2}%
    }{%
      \def\tempa{#1}%
      \def\tempb{tocindent-1}\ifx\tempa\tempb\else
      \def\tempb{tocindent0}\ifx\tempa\tempb\else
      \def\tempb{tocindent1}\ifx\tempa\tempb\else
      \def\tempb{tocindent2}\ifx\tempa\tempb\else
      \def\tempb{tocindent3}\ifx\tempa\tempb\else
        \orig@newlabel{#1}{#2}%
      \fi\fi\fi\fi\fi
    }%
  }%
}
\makeatother
\documentclass[12pt,reqno]{amsart}

\usepackage{iftex}
\ifpdftex
  \usepackage{lmodern}
  \usepackage[T1]{fontenc}
\else
  \usepackage{fontspec}
\fi
\usepackage{setspace}
\usepackage{microtype}
\usepackage{mathrsfs}
\usepackage[top=1in, bottom=1.2in, left=1in, right=1in, footskip=30pt]{geometry}
\allowdisplaybreaks
\usepackage[foot]{amsaddr}
\usepackage{mathtools}

\usepackage[table]{xcolor}
\usepackage{graphicx}

\usepackage{enumitem}
\usepackage{subcaption}
\usepackage[normalem]{ulem}
\usepackage{thmtools}
\makeatletter
\@ifundefined{newcounteralias}{}{%
  \renewcommand\thmt@autorefsetup{\@xa\def\csname\thmt@envname autorefname\@xa\endcsname\@xa{\thmt@thmname}}%
}
\makeatother
\usepackage{xspace}
\usepackage{verbatim}

\usepackage{array}
\usepackage{multirow}
\usepackage{rotating}
\usepackage{tabularx}
\usepackage{makecell}
\usepackage{booktabs}
\usepackage{float}

\usepackage[american]{babel}
\usepackage{csquotes}
\usepackage[maxbibnames=99, style=ext-authoryear-comp, sorting=nyt, sortcites=true, natbib=true, date=year, articlein=false, backend=biber]{biblatex} 

\usepackage{etoolbox}
\makeatletter
\patchcmd{\@maketitle}
  {\ifx\@empty\@dedicatory}
  {\ifx\@empty\@date \else {\vskip3ex \centering\footnotesize\@date\par\vskip1ex}\fi
   \ifx\@empty\@dedicatory}
  {}{}
\patchcmd{\@maketitle}
  {\ifx\@empty\@date\else \@footnotetext{\@setdate}\fi}
  {}{}{}
\patchcmd{\@settitle}{\uppercasenonmath\@title}{\Large}{}{}
\patchcmd{\@setauthors}{\MakeUppercase}{\normalsize}{}{}
\makeatother

\usepackage[american]{datetime2}
\DTMnewdatestyle{monthyeardate}{%
}
\AtBeginDocument{\DTMsetdatestyle{monthyeardate}}

\definecolor{linkcol}{RGB}{233,32,32}
\usepackage{hyperref}
\hypersetup{verbose,breaklinks,colorlinks=true,urlcolor=linkcol, linkcolor=linkcol, citecolor=linkcol}

\usepackage{cleveref}
\usepackage{crossreftools}

\usepackage[appendix=append, bibliography=common, synctex=no]{apxproof}
\makeatletter
\@ifundefined{theaxp@theoremcounter}{}{%
  \renewcommand{\theaxp@theoremcounter}{\arabic{axp@theoremcounter}}%
}
\makeatother
\renewcommand{\appendixprelim}{}
\renewcommand{\appendixprelim}[1]{}
\renewcommand{\appendixsectionformat}[2]{Proofs for Section~#1}

\declaretheoremstyle[name=Example,bodyfont=\normalfont\itshape]{example}
\declaretheoremstyle[name=Remark,bodyfont=\normalfont\itshape]{remark}

\newtheoremrep*{theorem}{Theorem}[section]
\newtheoremrep*{lemma}[theorem]{Lemma}
\newtheoremrep*{corollary}[theorem]{Corollary}

\renewcommand{\appendixproofname}[2]{Proof of #1~#2}

\newlist{thmeqba}{enumerate}{1}
\setlist[thmeqba,1]{label=(\thetheorem.\arabic*),ref=\thetheorem.\arabic*}
\crefname{thmeqbai}{equilibrium}{equilibria}

\newlist{thmresults}{enumerate}{1}
\setlist[thmresults,1]{label=(\arabic*),ref=\thetheorem.\arabic*}
\crefname{thmresultsi}{theorem}{theorem}

\newlist{lmaresults}{enumerate}{1}
\setlist[lmaresults,1]{label=(\arabic*),ref=\thelemma.\arabic*}
\crefname{lmaresultsi}{lemma}{lemma}

\newlist{thmeqbacond}{enumerate}{1}
\setlist[thmeqbacond,1]{label=(\thetheorem.\arabic*),ref=\thetheorem.\arabic*}
\crefname{thmeqbacondi}{condition}{conditions}

\newlist{correqba}{enumerate}{1}
\setlist[correqba,1]{label=(\thecorollary.\arabic*),ref=\thecorollary.\arabic*}
\crefname{correqbai}{equilibrium}{equilibria}

\let\citeasnoun=\citet
\DeclareMathOperator{\ch}{co}

\newcommand{\normalref}[1]{\Cref{#1}}

\crefformat{equation}{eq.~#2#1#3}
\Crefformat{equation}{Equation~#2#1#3}

\crefrangeformat{equation}{eqs.~#3#1#4 to~#5#2#6}
\Crefrangeformat{equation}{Equations~#3#1#4 to~#5#2#6}

\crefmultiformat{equation}{eqs.~#2#1#3}{ and~#2#1#3}{, #2#1#3}{ and~#2#1#3}
\Crefmultiformat{equation}{Equations~#2#1#3}{ and~#2#1#3}{, #2#1#3}{ and~#2#1#3}

\makeatletter
\let\orig@newlabel\newlabel
\makeatother

\begin{document}

\title{Electoral competition with disagreement}

\let\notblind = 1
\if1\notblind
{
\author{Brendan Kline}
\address{University of Texas at Austin, Austin, Texas, USA}
\email{brendan.kline@utexas.edu}
\date{\today}
}\fi

\if0\notblind
{
} \fi

\begin{abstract}What happens when candidates disagree about the preferences of voters in a spatial model of electoral competition?  Even a small amount of disagreement allows for a large policy gap between the candidates in equilibrium. This is studied for office-motivated candidates and policy-motivated candidates. 

  Keywords: Electoral competition, spatial voting model, median voter theorem, disagreement, office-motivated candidates, policy-motivated candidates. 
  JEL Codes: C72, D72
\end{abstract}

\maketitle

\section{Introduction and model}

In standard spatial models of electoral competition following \textcite{Hotelling1929,Black1948,Downs1957}, it is assumed that the candidates have the same beliefs about the policy preferences of the voters. This paper shows that the equilibrium of these models is particularly sensitive to this assumption.  

In the model considered in this paper, there are two candidates $i \in \{A, B\}$ who simultaneously announce a policy position $\rho_i \in [0,1]$. The unit interval $[0,1]$ is the domain of the possible policies: if $x < y$ are two policy positions, then $x$ is more liberal than $y$, and equivalently $y$ is more conservative than $x$.

There is a set of voters. As in \textcite{Downs1957}, each voter $j$ has an ideal policy $\theta_j \in [0,1]$ and casts its vote for the candidate with a policy position closest to $\theta_j$. If the candidates are equally close to $\theta_j$, then voter $j$ randomly casts its vote with equal probability among the candidates. As standard in this literature, this behavior can be microfounded when voters have single-peaked preferences. 

The candidate receiving the greatest fraction of the vote wins the election. If both candidates receive the same fraction of votes, then the election is decided by randomly choosing a candidate with equal probability.

Candidates are the strategic decision makers, corresponding to the announcement of policy positions. The paper considers two different utility functions for the candidates. In the first setup in this paper in \Cref{section:office}, candidates are office-motivated, so they only care about winning the election. In the second setup in this paper in \Cref{section:policy}, candidates are policy-motivated, so they care about the policy that is enacted, according to their utility function over policies.

In either setup, the decision problem facing the candidates involves their beliefs about the fraction of the vote they will get for each possible arrangement of policy positions. So far, this follows the standard spatial model of electoral competition. 

The key departure from the standard model is that candidates do not necessarily share the same beliefs about the voters. Specifically, candidate $i \in \{A, B\}$ believes that it would receive a fraction $F_i(\rho)$ of the vote if each voter with an ideal policy position at least as liberal as $\rho$ voted for candidate $i$. Equivalently, $F_i(\rho)$ is the fraction of the voters that candidate $i$ believes to have an ideal policy that is at least as liberal as the policy position $\rho$. If the actual distribution of voters' ideal policies is $F$, then the beliefs of the candidates are correct if $F_A = F_B = F$. This implies, in particular, that the standard setup of a spatial model of electoral competition is a special case of the setup in this paper. The distributions $F_A$ and $F_B$ are assumed atomless with everywhere strictly positive density.

Thus, as a key point of departure from the literature, candidates are allowed to have different beliefs about the preferences of the voters, when $F_A \neq F_B$. Furthermore, incorrect beliefs are allowed. In particular, when candidates have different beliefs, at least one candidate must have incorrect beliefs. There is considerable empirical evidence that different people have different and often incorrect political beliefs, in particular but not only about the political views of their political opponents (e.g., \textcite{kuklinski2000misinformation,levendusky2016misperceptions,ahler2018parties,jerit2020political}). This paper takes beliefs as primitives, and beliefs do not need to satisfy any (mutual) consistency conditions. In particular, this paper does not require that candidates share a ``common prior.'' Some other models allow for candidates to have private information about the voters, maintaining the common prior assumption. As discussed further in \Cref{section:discussion}, the predictions from those models differ substantially from the prediction of the models considered in this paper. \textcite{morris1995common} discusses arguments for studying models without a common prior. \citeasnoun{che2009opinions} put the main idea very nicely: ``there is a significant and growing literature that analyzes games with heterogeneous priors. Such an open disagreement may arise from various sources: individuals may simply be endowed with different prior beliefs [...] or they may update [...] differently [...].''\footnote{As with some other papers in this literature concerning heterogenous priors, the idea is that the candidates have different priors and this is common knowledge.} 

One further motivation for the possibility that candidates have different beliefs comes from the literature on partial identification (e.g., \textcite{tamer2010partial,bontemps2017set,ho2017partial,molinari2020microeconometrics,kline2021moment,kline2023recent}), which concerns what can be learned under data limitations. Non-interested readers may totally skip this motivation without losing the main thread of the paper. Specifically, this motivation arises from the consequence of candidates having different beliefs in settings where candidates get survey data on \emph{some} but not \emph{all} voters, due to survey non-response.\footnote{Suppose that there is a binary random variable $R$ that divides the overall voting population into two subpopulations. The following provides a stylized sketch of this idea; clearly, following the broader literature on partial identification, it could be extended in various ways. The subpopulation with $R = 1$ are those voters who respond to a political survey; the subpopulation with $R = 0$ are those voters who do not respond. Then, following the same reasoning as in \textcite[Section 2.1]{manski2007identification}, by the law of total probability, the true distribution of voters' ideal policies is $F(\rho) = F(\rho|R=1)P(R = 1) + F(\rho|R=0)P(R=0)$. The political survey can be taken to provide the value of $F(\rho|R=1)$. But such data says nothing about $F(\rho|R=0)$, because this is the distribution of the ideal policies for the subpopulation of voters that did not respond to the survey. Instead, following the logic of partial identification, candidates must ``fill in'' $F(\rho|R=0)$ using their own totally subjective beliefs, which cannot be learned or revised from such data. When candidate $i$ believes non-respondents have ideal policies given by the subjective distribution $F_i(\rho|R=0)$, then candidates can have different overall beliefs about the distribution of voters' ideal policies, even when there is such objective data about \emph{some} of the voters. This can be formalized to persist in a Bayesian estimation setup, as in \textcite{poirier1998revising,moon2012bayesian,kline2016bayesian,giacomini2021robust}. See also for example \textcite{dominitz2026using} for a direct analysis of such ideas in political polling.} 

The core idea of relaxing the assumption of a common prior is non-standard, but it is present across a range of papers. Indeed, the \citeasnoun{wilson1987gametheoretic} doctrine indicates the importance of relaxing this sort of assumption. For example, \citeasnoun{yildiz2003bargaininga} concerns bargaining without a common prior, and the literature on ``robust mechanism design'' (e.g., \citeasnoun{bergemann2005robust,chung2007foundations}) relaxes common knowledge assumptions. Papers like \citeasnoun{vandensteen2004rational,eliaz2008consumer,grubb2009selling} model ``optimism'' or ``overconfidence'' by relaxing the common prior assumption. Some of the results in \Cref{section:policy} can be interpreted as concerning candidate ``optimism'' (or ``pessimism'') about the alignment between a candidate's own ideal point and the voters' ideal points. The description in \citeasnoun[footnote 1]{vandensteen2004rational} is particularly direct: ``[...] nothing is said about those priors themselves, which are primitives of the model.'' As also noted throughout this literature, relaxing the common prior assumption does not imply that the decision makers in the game are somehow ``irrational'' or ``unsophisticated,'' as noted again directly in \citeasnoun{vandensteen2004rational}: ``Differing beliefs do not contradict the economic paradigm [...]'' which also quotes \citeasnoun[p 496]{harsanyi1968games} who writes ``even if two individuals have exactly the same information and are at exactly the same high level of intelligence, they may very well assign different subjective probabilities to the very same events.'' \citeasnoun{dixit2007political} consider a model without a common prior that \emph{generates} political polarization, motivating this by observing in footnote h that ``Indeed, open disagreement issues are often the essence of political problems.'' 

Political behavior is a particularly fruitful area of study relative to issues of heterogeneous (or biased, etc.) priors and beliefs. \citeasnoun{ortoleva2015overconfidence} studies overconfidence; as already noted above, some results in this paper could be interpreted as concerning overconfidence. \citeasnoun{leyaouanq2023modela} investigates the \emph{formation} of motivated beliefs among voters. \citeasnoun{liu2024information} studies the relationship between voter information and polarization. \citeasnoun{mitra2025voting} studies the impact of biased news on voting behavior. \citeasnoun{mcmurray2017ideology} explores a voting model involving voters with different beliefs about how policy impacts public welfare. \citeasnoun{levy2022misspecified} concerns a model where groups differ in their beliefs about a relevant data generating process.

Many other papers also emphasize the importance of heterogeneous priors and beliefs in political behavior. Overall, this paper follows this strand of the literature and its perspective, motivated by the same basic observation that the assumption of a common prior may be too strong. This paper explores specifically the case of electoral competition.

We say that the candidates ``disagree about the median voter'' if $F_A^{-1}(\frac{1}{2}) \neq F_B^{-1}(\frac{1}{2})$. This is a very weak notion of disagreement, since it only requires that the candidates disagree \emph{even slightly} about the preferences of the median voter. Conversely, if $F_A^{-1}(\frac{1}{2}) = F_B^{-1}(\frac{1}{2})$, then we say that the candidates ``agree on the median voter.''

\Cref{section:office} concerns office-motivated candidates. The paper shows that even a \emph{small} amount of ``disagreement about the median voter'' allows for a \emph{large} policy gap between the candidates in equilibrium. The distance between the policy positions announced by the candidates can be very large if they disagree even minimally about the preferences of the voters. For example, \Cref{example:office:starkdifference:oppositemed} considers a case where the candidates disagree about the median voter by an arbitrarily small amount, and shows that there is an equilibrium where the candidates announce policies on the extreme opposite sides of the policy space. Moreover, as illustrated by this result, in equilibrium candidates do not necessarily announce the policy position that is ideal for the voter they believe to be the median voter. This policy announcement of the candidates is \emph{an} equilibrium, but the equilibrium is not unique.

\Cref{section:policy} concerns policy-motivated candidates. The set of equilibria depends on the arrangement of the candidates' ideal policies and the candidates' beliefs about the voters. For example, \Cref{corollary:policy:exampleeqm:allinline} considers a case where each candidate believes that the median voter ``agrees'' with but is more moderate than the candidate itself, and shows that it can be an equilibrium for both candidates to announce their ideal policies. This can happen even if there is only a \emph{small} amount of ``disagreement about the median voter,'' including cases where the candidates themselves have substantially different ideal policies.

Except for the special case when candidates ``agree about the median voter,'' these models tend to generate a \emph{continuum} of equilibria. This further implies that the ``median voter theorem'' is particularly sensitive to the condition that the candidates share beliefs about the preferences of the voters. Of course, exactly as with any setting involving multiple equilibria, the model is silent about \emph{which} of the equilibria will arise.

\Cref{section:robust} shows the sense in which these results are themselves robust to the addition of some uncertainty that results in candidates having \emph{non-point beliefs about the distribution} of the ideal policies of the voters. Essentially, this means that the results remain basically the same in a model where the candidates $i = A, B$ have priors $\pi_i$ \emph{over the distribution} of voters' ideal policies, as long as those priors are ``sufficiently close'' to saying that candidate $A$ believes the distribution of ideal policies is $F_A$ and candidate $B$ believes the distribution of ideal policies is $F_B$, as above.

As discussed more in \Cref{section:discussion}, these results stand in contrast to quite a few other results in the literature on spatial voting models, where the ``median voter theorem'' is often found to be relatively robust to (small) deviations from the standard spatial voting model setup. This existing literature includes other results that also focus on what the candidates believe, but focusing on different models. For example, as discussed more in \Cref{section:discussion}, some of those models consider cases where the candidates receive private signals while maintaining a common prior assumption; others consider cases with different incentives or voting setups, like probabilistic voting rather than Downsian voting. Obviously, one may ask which model is ``correct;'' this paper takes the reserved perspective that it begins with a textbook standard model, perturbs it slightly, and asks what happens. As the literature already establishes, \emph{other} perturbations would lead to different results. For example, as generally representative of a wide strand of this literature, \citeasnoun{calvert1985robustness} observes ``small departures from the classic assumptions lead to only small departures from convergence,'' referring of course to the particular departures considered there (and the related literature finding similar results).

Overall, whereas some existing results indicate that the ``median voter theorem'' is robust to {\em certain} deviations from candidates sharing the same beliefs about the voters, this paper shows that the ``median voter theorem'' is not robust to this particular deviation from candidates sharing the same beliefs about the voters. It is familiar from the literature that ``small'' deviations from the standard model can lead to ``small'' gaps in the policies proposed by the candidates. This paper shows the result where a ``small'' deviation from the standard model can lead to a ``large'' gap. 

The appendices provide the proofs.

\section{Equilibrium with office-motivated candidates}\label{section:office}

In this section, candidates are office-motivated; a candidate's utility is $1$ upon winning the election and $0$ upon losing the election. Consequently, each candidate is trying to maximize its probability that it wins the election. 

Both candidates know that voters cast their votes based on their policy preferences, and the candidates' policy announcements $\rho_A$ and $\rho_B$. Similar to \textcite{Downs1957}, candidate $i$ believes it will win (lose) if it believes it will get strictly more (less) than $\frac{1}{2}$ of the vote, according to its beliefs about the voters $F_i$. Unlike \textcite{Downs1957}, possibly $F_A \neq F_B$. Also, candidate $i$ believes it will tie the vote (and hence actually win office with probability $\frac{1}{2}$) if it believes it will get exactly $\frac{1}{2}$ of the vote, according to its beliefs about the voters $F_i$.

\Cref{theorem:office} completely characterizes pure strategy equilibrium arrangements of policy announcements. However, first, \Cref{lemma:medians} provides a useful (but obvious) characterization of when the candidates ``disagree about the median voter'' (i.e., $F_A^{-1}(\frac{1}{2}) \neq F_B^{-1}(\frac{1}{2})$).

\begin{lemmarep}
  \label{lemma:medians}
  The candidates ``disagree about the median voter'' (i.e., $F_A^{-1}(\frac{1}{2}) \neq F_B^{-1}(\frac{1}{2})$) if and only if either: $F_A(\rho) < \frac{1}{2}$ and $F_B(\rho) > \frac{1}{2}$ for some $\rho \in [0,1]$, or $F_A(\rho) > \frac{1}{2}$ and $F_B(\rho) < \frac{1}{2}$ for some $\rho \in [0,1]$.
\end{lemmarep}

\begin{appendixproof}
  $F_A^{-1}(\frac{1}{2}) \neq F_B^{-1}(\frac{1}{2})$ is equivalent to $F_A^{-1}(\frac{1}{2}) > F_B^{-1}(\frac{1}{2})$ or $F_A^{-1}(\frac{1}{2}) < F_B^{-1}(\frac{1}{2})$. 
  
  Consider the former inequality.  This is equivalent to existence of $\rho$ such that $F_B^{-1}(\frac{1}{2}) < \rho < F_A^{-1}(\frac{1}{2})$, which is equivalent to $\frac{1}{2} < F_B(\rho)$ and $F_A(\rho) < \frac{1}{2}$.

  Consider the latter inequality. This is equivalent to existence of $\rho$ such that $F_A^{-1}(\frac{1}{2}) < \rho < F_B^{-1}(\frac{1}{2})$, which is equivalent to $\frac{1}{2} < F_A(\rho)$ and $F_B(\rho) < \frac{1}{2}$. 
\end{appendixproof}

\begin{toappendix}
  \label{section:proofs}
\end{toappendix}

\begin{theoremrep}
  \label{theorem:office} 
  Suppose candidates are office-motivated. Then a pure strategy equilibrium exists, and the only pure strategy equilibria are:

  \begin{thmeqba}
    \item \label{theorem:office:AlB} $\rho_A < \rho_B$ that satisfy $\frac{\rho_A + \rho_B}{2} > F_A^{-1}(\frac{1}{2})$ and $\frac{\rho_A + \rho_B}{2} < F_B^{-1}(\frac{1}{2})$
    \item \label{theorem:office:AgB} $\rho_A > \rho_B$ that satisfy $\frac{\rho_A + \rho_B}{2} < F_A^{-1}(\frac{1}{2})$ and $\frac{\rho_A + \rho_B}{2} > F_B^{-1}(\frac{1}{2})$
    \item \label{theorem:office:AeB} $\rho_A = \rho = \rho_B$ when $\rho = F_A^{-1}(\frac{1}{2})$ and $\rho = F_B^{-1}(\frac{1}{2})$
  \end{thmeqba}

 \Cref{theorem:office:AlB,theorem:office:AgB} happen only when the candidates disagree about the median voter; \Cref{theorem:office:AeB} happens only when the candidates agree about the median voter.

  And all equilibria for a given $F_A$ and $F_B$ have the same ordering of policy announcements, defined as:
  \begin{enumerate}
    \item $\rho_A < \rho_B$; all of which have $\frac{\rho_A + \rho_B}{2} > F_A^{-1}(\frac{1}{2})$ and $\frac{\rho_A + \rho_B}{2} < F_B^{-1}(\frac{1}{2})$
    \item $\rho_A > \rho_B$; all of which have $\frac{\rho_A + \rho_B}{2} < F_A^{-1}(\frac{1}{2})$ and $\frac{\rho_A + \rho_B}{2} > F_B^{-1}(\frac{1}{2})$
    \item $\rho_A = \rho_B = \rho$; which has $\rho = F_A^{-1}(\frac{1}{2})$ and $\rho = F_B^{-1}(\frac{1}{2})$
  \end{enumerate}
\end{theoremrep}

\begin{appendixproof} 
  Consider the case in \Cref{theorem:office:AlB}. That is, suppose that $\rho_A < \rho_B$, and suppose that $F_A(\frac{\rho_A + \rho_B}{2}) > \frac{1}{2}$ and $F_B(\frac{\rho_A + \rho_B}{2}) < \frac{1}{2}$. The case in \Cref{theorem:office:AgB} follows similarly.
  
  Since $\rho_A < \rho_B$, candidate $A$ believes that all voters more liberal than $\frac{\rho_A + \rho_B}{2}$ will vote for $A$; and candidate $B$ believes that all voters more conservative than $\frac{\rho_A + \rho_B}{2}$ will vote for $B$. Because beliefs have a density by assumption, the case of indifferent voters is irrelevant. Therefore, candidate $A$ believes it will get share $F_A(\frac{\rho_A + \rho_B}{2})$ of the vote, and candidate $B$ believes it will get share $1 - F_B(\frac{\rho_A + \rho_B}{2})$ of the vote. Consequently, both candidates believe that they will win the election, so there is no incentive to deviate. Therefore, this is a pure strategy equilibrium.

  Furthermore, for policy announcements $\rho_A < \rho_B$ to be an equilibrium, it must be that $F_A(\frac{\rho_A + \rho_B}{2}) > \frac{1}{2}$ and $F_B(\frac{\rho_A + \rho_B}{2}) < \frac{1}{2}$. First, no pure strategy equilibrium can have either that $F_A(\frac{\rho_A + \rho_B}{2}) < \frac{1}{2}$ or $F_B(\frac{\rho_A + \rho_B}{2}) > \frac{1}{2}$. In either such case, at least one candidate believes it will lose the election for sure and therefore that candidate has a profitable deviation to announcing the same policy as its opponent, giving it a $\frac{1}{2}$ probability of winning the election. Also, no pure strategy equilibrium can have either $F_A(\frac{\rho_A + \rho_B}{2}) = \frac{1}{2}$ or $F_B(\frac{\rho_A + \rho_B}{2}) = \frac{1}{2}$. In the former such case, by strictly positive density, $F_A(\rho_B) > \frac{1}{2}$ since $\rho_B > \frac{\rho_A + \rho_B}{2}$, so candidate $A$ has an incentive to announce a policy just on the liberal side of $\rho_B$. In the latter such case, $F_B(\rho_A) < \frac{1}{2}$ since $\rho_A < \frac{\rho_A + \rho_B}{2}$, so candidate $B$ has an incentive to announce a policy just on the conservative side of $\rho_A$. 

  Consequently, pure strategy equilibrium with $\rho_A < \rho_B$ must have $F_A(\frac{\rho_A + \rho_B}{2}) > \frac{1}{2}$ and $F_B(\frac{\rho_A + \rho_B}{2}) < \frac{1}{2}$, and all $\rho_A < \rho_B$ with this property are pure strategy equilibria. 

  Consider the case in \Cref{theorem:office:AeB}. That is, suppose that $\rho_A = \rho = \rho_B$.  If $F_A(\rho) = \frac{1}{2} = F_B(\rho) $, then neither candidate has an incentive to deviate, so this is an equilibrium. If either candidate announced a different policy, they would believe that they would lose the election, rather than tie. However, if $F_i(\rho) \neq \frac{1}{2}$ for some candidate $i$ then candidate $i$ has an incentive to deviate slightly. If $F_i(\rho) < \frac{1}{2}$, then candidate $i$ has an incentive to deviate to a slightly more conservative policy. If $F_i(\rho) > \frac{1}{2}$, then candidate $i$ has an incentive to deviate to a slightly more liberal policy.

  To see that there is always a pure strategy equilibrium, note that if there is $\rho$ such that $F_A(\rho) = \frac{1}{2} = F_B(\rho)$, then $\rho_A = \rho = \rho_B$ is an equilibrium. Otherwise, by \Cref{lemma:medians}, there is $\rho$ such that $F_i(\rho) < \frac{1}{2}$ and $F_j(\rho) > \frac{1}{2}$, for some arrangement of the indexing. Then let $\rho_i = \rho + \epsilon$ and $\rho_j = \rho - \epsilon$, so that $\rho_i > \rho_j$. It follows that $\frac{\rho_A + \rho_B}{2} = \rho$, so $F_i(\frac{\rho_A + \rho_B}{2}) < \frac{1}{2}$ and $F_j(\frac{\rho_A + \rho_B}{2}) > \frac{1}{2}$, so this is an equilibrium.

  Finally, to see that all pure strategy equilibria have the same ordering of policy announcements: if there is $\rho$ such that $F_A(\rho) = \frac{1}{2} = F_B(\rho)$, then there cannot be $\rho'$ such that $F_A(\rho') > (<) \frac{1}{2}$ and $F_B(\rho') < (>) \frac{1}{2}$, since $F_A$ and $F_B$ are strictly increasing. Thus, if there is an equilibrium of the form in \Cref{theorem:office:AeB}, there cannot be an equilibrium in the form of \Cref{theorem:office:AlB,theorem:office:AgB}. Similarly, since $F_A$ and $F_B$ are strictly increasing, if there is $\rho'$ such that $F_A(\rho') > \frac{1}{2}$ and $F_B(\rho') < \frac{1}{2}$, then there can not be $\rho''$ such that the sense of the inequalities are (weakly) switched. Thus, if there is an equilibrium of the form in \Cref{theorem:office:AgB}, there cannot be an equilibrium in the form of \Cref{theorem:office:AlB,theorem:office:AeB}. And similarly, if there is an equilibrium of the form in \Cref{theorem:office:AlB}, there cannot be an equilibrium in the form of \Cref{theorem:office:AgB,theorem:office:AeB}.

  Note that \Cref{theorem:office:AlB,theorem:office:AgB} happen only when candidates disagree about the median voter, given the characterization in \Cref{lemma:medians}. And \Cref{theorem:office:AeB} happens only when candidates agree about the median voter.  
\end{appendixproof}

According to \Cref{theorem:office}, candidates announce the same policy position exactly in case they agree about the median voter, as in \Cref{theorem:office:AeB}. And, in that case, both candidates announce the same policy position as the ideal policy of the median voter. Thus, when candidates \emph{do} agree about the median voter, \Cref{theorem:office} reproduces the standard ``median voter theorem.'' 

However, \Cref{theorem:office} also shows that if the candidates disagree about the median voter, the candidates \emph{must} make different policy announcements in equilibrium. This result shows that disagreement about voter preferences can be a simple explanation for real-world candidates making different policy announcements.

Therefore, \Cref{theorem:office} also shows that the ``median voter theorem'' arises \emph{only} when candidates agree about the median voter. In particular, note that the candidates \emph{do not} necessarily announce the policy position that is ideal for the voter they believe to be the median voter. This represents a \emph{qualitative} difference from the standard ``median voter theorem.'' In fact, even a small amount of disagreement about the median voter opens up the possibility for candidates to make significantly different policy announcements. The magnitude of the policy gap is explored more, below.

Rather than the ``median voter theorem'' holding, when candidates disagree about the median voter, as in \Cref{theorem:office:AlB,theorem:office:AgB}, the notions of a ``liberal candidate'' and a ``conservative candidate'' are well-defined: all pure strategy equilibria have the same candidate take a more liberal position than its opponent. The ``liberal candidate'' is the one who believes the median voter is more liberal than the median voter according to the beliefs of the ``conservative candidate.''  However, the ``liberal candidate'' need not make a policy announcement corresponding to the ideal policy of who it believes to be the (relatively liberal) median voter and the ``conservative candidate'' need not make a policy announcement corresponding to the ideal policy of who it believes to be the (relatively conservative) median voter.

\Cref{example:office:starkdifference:oppositemed} shows that even if there is \emph{minimal} disagreement between the candidates about voter preferences, in equilibrium the candidate policy announcements can be \emph{very far} apart.\footnote{Note that since $F_A$ and $F_B$ are assumed to have everywhere strictly positive densities, $F_i^{-1}(\frac{1}{2})$ cannot be the endpoints of the policy space, $0$ or $1$.} Therefore, as discussed already in the introduction, the predictions of the model are very sensitive to whether the candidates ``agree'' or ``disagree'' about the median voter.

\begin{corollaryrep}
  \label{example:office:starkdifference:oppositemed} 
  Suppose candidates are office-motivated. Suppose $F_A^{-1}(\frac{1}{2}) < \frac{1}{2}$ and $F_B^{-1}(\frac{1}{2}) > \frac{1}{2}$. Then it is a pure strategy equilibrium for candidate $A$ to announce $\rho_A = \epsilon$ and for candidate $B$ to announce $\rho_B = 1 - \epsilon$, for any $\epsilon \in [0, \frac{1}{2})$. 
\end{corollaryrep}

\begin{appendixproof}
  Note that $\rho_A < \rho_B$ and $\frac{\rho_A + \rho_B}{2} = \frac{1}{2}$. And note that $F_A(\frac{1}{2}) > \frac{1}{2}$ and $F_B(\frac{1}{2}) < \frac{1}{2}$. This is \Cref{theorem:office:AlB}.
\end{appendixproof}

In particular, \Cref{example:office:starkdifference:oppositemed} shows that if the candidates disagree about whether the median voter has an ideal policy above or below the middle of the policy space (i.e., $\frac{1}{2}$),\footnote{Note this ``instance'' of $\frac{1}{2}$ in the paper concerns the middle of the policy space, which is different from the other ``instance'' of $\frac{1}{2}$ in the paper which concerns the median voter.} then one candidate announcing policy $0$ and the other announcing policy $1$ is an equilibrium. Thus, even a very small disagreement can result in big policy differences. Also, note that candidates are not necessarily announcing policies that they believe are ideal for who they believe to be the median voter.

\begin{corollaryrep}
  \label{example:office:starkdifference} 
  Suppose candidates are office-motivated. Suppose $F_A^{-1}(\frac{1}{2}) < F_B^{-1}(\frac{1}{2}) < \frac{1}{2}$. Then it is a pure strategy equilibrium for candidate $A$ to announce $\rho_A = 0$ and for candidate $B$ to announce $\rho_B = 2 F_B^{-1}(\frac{1}{2}) - \epsilon$, for sufficiently small $\epsilon > 0$.
\end{corollaryrep}

\begin{appendixproof}
  Let $a = F_A^{-1}(\frac{1}{2})$ and $b = F_B^{-1}(\frac{1}{2})$. At exactly $(\rho_A, \rho_B) = (0, 2b)$, it holds that $F_A(\frac{\rho_A + \rho_B}{2}) = F_A(b) > F_A(a) = \frac{1}{2}$ and $F_B(\frac{\rho_A + \rho_B}{2}) = F_B(b) = \frac{1}{2}$. Therefore, using continuity of the beliefs, at $(\rho_A, \rho_B) = (0, 2b - \epsilon)$ for sufficiently small $\epsilon > 0$, the sense of the inequality concerning $F_A$ is unchanged, and the equality concerning $F_B$ becomes a strict inequality with $F_B(\frac{\rho_A + \rho_B}{2}) < \frac{1}{2}$. This is \Cref{theorem:office:AlB}.
\end{appendixproof}

\Cref{example:office:starkdifference} shows that there can be big policy differences with very small disagreements about voter preferences, even if candidates agree about whether the median voter has an ideal policy above or below the middle of the policy space (i.e., $\frac{1}{2}$). In the case of \Cref{example:office:starkdifference}, both candidates believe that the median voter has an ideal policy more liberal than the middle of the policy space. A similar sort of equilibrium is possible when both candidates believe that the median voter has an ideal policy more conservative than the middle of the policy space. So, for example, if $F_A^{-1}(\frac{1}{2}) = 0.489$ and $F_B^{-1}(\frac{1}{2}) = 0.49$, then it is an equilibrium to have $(\rho_A, \rho_B) = (0,0.98 - \epsilon)$ for sufficiently small $\epsilon > 0$.

Overall, this section shows that when candidates are office-motivated, the predictions of the spatial model of electoral competition are very sensitive to whether the candidates ``agree'' or ``disagree'' about the ideal policy of the median voter. Even a \emph{very small} amount of disagreement about the ideal policy of the median voter can lead to a \emph{very large} difference in policy announcements, showing that the ``median voter theorem'' is fragile relative to this particular deviation from the standard setup of the spatial model of electoral competition. As discussed further in \Cref{section:discussion}, this sensitivity stands in contrast to other results in the literature that show that the ``median voter theorem'' is relatively robust to \emph{different} small deviations from the standard setup of the spatial model of electoral competition.

\section{Equilibrium with policy-motivated candidates}\label{section:policy}

Instead of wanting to win office, candidates might have preferences over the policy enacted. In this section, candidates are policy-motivated. Each candidate has preferences over enacted policies in the same way as the voters in the previous section. Specifically, the ideal policy of candidates $A$ and $B$ are $\theta_A$ and $\theta_B$, respectively. As standard in this literature, candidates credibly commit to their policy announcement, so that the policy announcement is actually enacted upon winning the election.\footnote{This assumption can also be viewed as implicit in the analysis of office-motivated candidates, although in that model the candidates have no incentive to change their policy after winning the election. A different literature on ``citizen candidates'' following \textcite{osborne1996model,besley1997economic,besley1998sources}, allows winning candidates to implement a different policy. This literature has been developed further in, for example, \textcite{cadigan2002citizencandidate,dhillon2002multiple,cadigan2005citizen,usher2005assessing,brusco2011aggregatea,aytimur2016citizencandidate}.}

Each candidate $i \in \{A, B\}$ maximizes expected utility, and has a utility function over the enacted policy $\rho$, $u_i(\rho)$. The candidates' utility functions are assumed to satisfy two standard conditions: (i) they represent strictly single-peaked preferences, so that if $\rho'$ and $\rho''$ are policies such that $|\rho' - \theta_i| < |\rho'' - \theta_i|$ then $u_i(\rho') > u_i(\rho'')$. And, (ii) they are continuous functions.

In a technical appendix, \Cref{lemma:policy:conditions,theorem:policy:main} establish necessary conditions for policy announcements to be a pure strategy equilibrium. This provides some insight into the decision problem facing each candidate, and is useful to fully characterize equilibrium behavior. Based on \Cref{lemma:policy:conditions,theorem:policy:main}, \Cref{theorem:policy:simplifiedmain} fully characterizes the set of pure strategy equilibria for any specification of model primitives. The main goal of this paper is to explore the \emph{sensitivity} of the equilibria to the candidates' beliefs, as explored below.

\begin{theoremrep}
  \label{theorem:policy:simplifiedmain}
Suppose candidates are policy-motivated. A pure strategy equilibrium exists. Policy announcements $(\rho_A, \rho_B)$ are a pure strategy equilibrium if and only if they satisfy one of the following characterizations:

\begin{thmeqba}
\item \label{theorem:policy:simplifiedmain:AlB} $\rho_A < \rho_B$ and:
\begin{enumerate}
\item For candidate $A$, one of the following holds:
\begin{enumerate}
  \item \label{theorem:policy:simplifiedmain:Aeq} $F_A^{-1}(\frac{1}{2}) < \frac{\rho_A + \rho_B}{2}$ and $\rho_A = \theta_A$.
  \item \label{theorem:policy:simplifiedmain:Ain}  $F_A^{-1}(\frac{1}{2}) > \frac{\rho_A + \rho_B}{2}$ and $\min\{\theta_A, F^{-1}_A(\frac{1}{2})\} \leq \rho_B \leq \max\{\theta_A, F^{-1}_A(\frac{1}{2})\}$.
\end{enumerate}
\item For candidate $B$, one of the following holds:
\begin{enumerate}
  \item \label{theorem:policy:simplifiedmain:Beq} $F_B^{-1}(\frac{1}{2}) > \frac{\rho_A + \rho_B}{2}$ and $\rho_B = \theta_B$. 
  \item \label{theorem:policy:simplifiedmain:Bin} $F_B^{-1}(\frac{1}{2}) < \frac{\rho_A + \rho_B}{2}$ and $\min\{\theta_B, F^{-1}_B(\frac{1}{2})\} \leq \rho_A \leq \max\{\theta_B, F^{-1}_B(\frac{1}{2})\}$. 
\end{enumerate}
\end{enumerate}
\item \label{theorem:policy:simplifiedmain:AeB} $\rho_A = \rho_B = \rho$ and:
\begin{enumerate}
  \item For both candidate $i = A$ and $i = B$:
  \begin{enumerate}
  \item \label{theorem:policy:simplifiedmain:equalannounce} $\min\{\theta_i, F^{-1}_i(\frac{1}{2})\} \leq \rho \leq \max\{\theta_i, F^{-1}_i(\frac{1}{2})\}$. 
  \end{enumerate}
\end{enumerate}
\item \label{theorem:policy:simplifiedmain:AgB} $\rho_A > \rho_B$ and:
\begin{enumerate}
\item For candidate $A$, one of the following holds:
\begin{enumerate}
  \item $F_A^{-1}(\frac{1}{2}) > \frac{\rho_A + \rho_B}{2}$ and $\rho_A = \theta_A$.
  \item $F_A^{-1}(\frac{1}{2}) < \frac{\rho_A + \rho_B}{2}$ and $\min\{\theta_A, F^{-1}_A(\frac{1}{2})\} \leq \rho_B \leq \max\{\theta_A, F^{-1}_A(\frac{1}{2})\}$.   
\end{enumerate}
\item For candidate $B$, one of the following holds:
\begin{enumerate}
  \item $F_B^{-1}(\frac{1}{2}) < \frac{\rho_A + \rho_B}{2}$ and $\rho_B = \theta_B$.
  \item $F_B^{-1}(\frac{1}{2}) > \frac{\rho_A + \rho_B}{2}$ and $\min\{\theta_B, F^{-1}_B(\frac{1}{2})\} \leq \rho_A \leq \max\{\theta_B, F^{-1}_B(\frac{1}{2})\}$.
\end{enumerate}
\end{enumerate}
\end{thmeqba}
\end{theoremrep}

\begin{appendixproof}
  The following provides a complete analysis of all possible combinations of the necessary conditions for pure strategy equilibrium from \Cref{theorem:policy:main}, where the first number is the condition for candidate $A$ and the second number is the condition for candidate $B$. It shows the reason that certain combinations are not possible, thereby establishing that the stated equilibria are indeed the only equilibria. It also characterizes the existence of specifications of model primitives that support a particular equilibrium, resulting in the claim in the last paragraph of the theorem.
\begin{enumerate}
  \item (\Cref{theorem:policy:main:winlib}, \Cref{theorem:policy:main:samepolicy,theorem:policy:main:winlib,theorem:policy:main:loselibcannot,theorem:policy:main:loselibtoocons,theorem:policy:main:loselibtoolib}): Requires contradictory orderings of $\rho_A$ and $\rho_B$. Therefore, cannot be an equilibrium for any specification of model primitives.
  \item (\Cref{theorem:policy:main:winlib}, \Cref{theorem:policy:main:wincon}): Is an equilibrium exactly when $F_A^{-1}(\frac{1}{2}) < \frac{\theta_A + \theta_B}{2} < F_B^{-1}(\frac{1}{2})$.
  \item (\Cref{theorem:policy:main:winlib}, \Cref{theorem:policy:main:loseconcannot}): Requires that $\theta_A = \rho_A = F_B^{-1}(\frac{1}{2})$.
  \item (\Cref{theorem:policy:main:winlib}, \Cref{theorem:policy:main:losecontoocons}): Requires that $\theta_A = \rho_A > F_B^{-1}(\frac{1}{2})$.
  \item (\Cref{theorem:policy:main:winlib}, \Cref{theorem:policy:main:losecontoolib}): Requires that $\theta_B \leq \rho_A = \theta_A$.
  \item (\Cref{theorem:policy:main:wincon}, \Cref{theorem:policy:main:winlib}): Requires that $\theta_A = \rho_A > \rho_B = \theta_B$.
  \item (\Cref{theorem:policy:main:wincon}, \Cref{theorem:policy:main:samepolicy,theorem:policy:main:wincon,theorem:policy:main:losecontoocons,theorem:policy:main:loseconcannot,theorem:policy:main:losecontoolib}): Requires contradictory orderings of $\rho_A$ and $\rho_B$.
  \item (\Cref{theorem:policy:main:wincon}, \Cref{theorem:policy:main:loselibcannot}): Requires that $\theta_A = \rho_A = F_B^{-1}(\frac{1}{2})$.
  \item (\Cref{theorem:policy:main:wincon}, \Cref{theorem:policy:main:loselibtoocons}): Requires that $\theta_A = \rho_A > F_B^{-1}(\frac{1}{2})$.
  \item (\Cref{theorem:policy:main:wincon}, \Cref{theorem:policy:main:loselibtoolib}): Requires that $\theta_B \leq \rho_A = \theta_A$.
  \item (\Cref{theorem:policy:main:loselibcannot}, \Cref{theorem:policy:main:samepolicy,theorem:policy:main:winlib,theorem:policy:main:loselibcannot,theorem:policy:main:loselibtoocons,theorem:policy:main:loselibtoolib}): Requires contradictory orderings of $\rho_A$ and $\rho_B$.
  \item (\Cref{theorem:policy:main:loselibcannot}, \Cref{theorem:policy:main:wincon}): Requires that $\theta_B = \rho_B = F_A^{-1}(\frac{1}{2})$.
  \item (\Cref{theorem:policy:main:loselibcannot}, \Cref{theorem:policy:main:loseconcannot}): Can be equilibrium when $\rho_B = F_A^{-1}(\frac{1}{2}) $ and $\rho_A = F_B^{-1}(\frac{1}{2})$. Note this implies the condition $F_B^{-1}(\frac{1}{2}) < \frac{\rho_A + \rho_B}{2} < F_A^{-1}(\frac{1}{2})$ exactly when $F_B^{-1}(\frac{1}{2}) < F_A^{-1}(\frac{1}{2})$.
  \item (\Cref{theorem:policy:main:loselibcannot}, \Cref{theorem:policy:main:losecontoocons}): Can be equilibrium when: $\rho_B = F_A^{-1}(\frac{1}{2})$ and $\theta_B \geq \rho_A > F_B^{-1}(\frac{1}{2})$. And $F_B^{-1}(\frac{1}{2}) < \frac{\rho_A + \rho_B}{2} < F_A^{-1}(\frac{1}{2})$ and $\rho_A < \rho_B = F_A^{-1}(\frac{1}{2})$.   For example, $F_B^{-1}(\frac{1}{2}) = 0.1$, $\rho_B = F_A^{-1}(\frac{1}{2}) = 0.9$, $\theta_B = 0.95$, with $\rho_A = 0.15$.
  \item (\Cref{theorem:policy:main:loselibcannot}, \Cref{theorem:policy:main:losecontoolib}): Requires that $\theta_B \leq \rho_A < F_B^{-1}(\frac{1}{2})$.
  \item (\Cref{theorem:policy:main:loselibtoocons},-): Requires that $\theta_A \geq \rho_B > F_A^{-1}(\frac{1}{2})$. Note that only \Cref{theorem:policy:main:wincon,theorem:policy:main:loseconcannot,theorem:policy:main:losecontoocons,theorem:policy:main:losecontoolib} are consistent with the ordering of $\rho$.
  \item (\Cref{theorem:policy:main:loselibtoolib}, \Cref{theorem:policy:main:samepolicy,theorem:policy:main:winlib,theorem:policy:main:loselibcannot,theorem:policy:main:loselibtoocons,theorem:policy:main:loselibtoolib}): Requires contradictory orderings of $\rho_A$ and $\rho_B$.
  \item (\Cref{theorem:policy:main:loselibtoolib}, \Cref{theorem:policy:main:wincon}): Requires that $\theta_B = \rho_B < F_A^{-1}(\frac{1}{2})$.
  \item (\Cref{theorem:policy:main:loselibtoolib}, \Cref{theorem:policy:main:loseconcannot}): Can be equilibrium when: $\theta_A \leq \rho_B < F_A^{-1}(\frac{1}{2})$. And $\rho_A = F_B^{-1}(\frac{1}{2})$. And $\rho_A < \rho_B$. And $F_B^{-1}(\frac{1}{2}) < \frac{\rho_A + \rho_B}{2} < F_A^{-1}(\frac{1}{2})$. For example, $\theta_A = 0.1$, $F_A^{-1}(\frac{1}{2}) = 0.9$, $F_B^{-1}(\frac{1}{2}) = 0.15$, with $\rho_A = F_B^{-1}(\frac{1}{2})$ and $\rho_B = 0.5$.
  \item (\Cref{theorem:policy:main:loselibtoolib}, \Cref{theorem:policy:main:losecontoocons}): Can be equilibrium when: $\theta_A \leq \rho_B < F_A^{-1}(\frac{1}{2})$. And $\theta_B \geq \rho_A > F_B^{-1}(\frac{1}{2})$.  And $\rho_A < \rho_B$.  And $F_B^{-1}(\frac{1}{2}) < \frac{\rho_A + \rho_B}{2} < F_A^{-1}(\frac{1}{2})$.  For example, $\theta_A = 0.1$, $\theta_B = 0.9$, $F_A^{-1}(\frac{1}{2}) = 0.9$, $F_B^{-1}(\frac{1}{2}) = 0.15$, with $\rho_A = 0.16$ and $\rho_B = 0.5$.
  \item (\Cref{theorem:policy:main:loselibtoolib}, \Cref{theorem:policy:main:losecontoolib}): Requires that $\theta_B \leq \rho_A < F_B^{-1}(\frac{1}{2})$.
  \item (\Cref{theorem:policy:main:loseconcannot}, \Cref{theorem:policy:main:winlib}): Requires that $F_A^{-1}(\frac{1}{2}) = \rho_B = \theta_B$.
  \item (\Cref{theorem:policy:main:loseconcannot}, \Cref{theorem:policy:main:samepolicy,theorem:policy:main:wincon,theorem:policy:main:loseconcannot,theorem:policy:main:losecontoocons,theorem:policy:main:losecontoolib}): Requires contradictory orderings of $\rho_A$ and $\rho_B$.
  \item (\Cref{theorem:policy:main:loseconcannot}, \Cref{theorem:policy:main:loselibcannot}): Can be equilibrium when $\rho_A = F_B^{-1}(\frac{1}{2})$ and $\rho_B = F_A^{-1}(\frac{1}{2})$. Note this implies the condition $F_A^{-1}(\frac{1}{2}) < \frac{\rho_A + \rho_B}{2} < F_B^{-1}(\frac{1}{2})$ exactly when $F_A^{-1}(\frac{1}{2}) < F_B^{-1}(\frac{1}{2})$.
  \item (\Cref{theorem:policy:main:loseconcannot}, \Cref{theorem:policy:main:loselibtoocons}): Is an equilibrium exactly when $\rho_B = F_A^{-1}(\frac{1}{2}) < \frac{\rho_A + \rho_B}{2} < F_B^{-1}(\frac{1}{2}) < \rho_A \leq \theta_B$. For example, $F_A^{-1}(\frac{1}{2}) = 0.15$, $F_B^{-1}(\frac{1}{2}) = 0.5$, $\theta_B = 0.9$, and $\rho_A = 0.55$ and $\rho_B = 0.15$.
  \item (\Cref{theorem:policy:main:loseconcannot}, \Cref{theorem:policy:main:loselibtoolib}): Requires that $\theta_B \leq \rho_A < F_B^{-1}(\frac{1}{2})$.
  \item (\Cref{theorem:policy:main:losecontoocons},-): Requires that $\theta_A \geq \rho_B > F_A^{-1}(\frac{1}{2})$. Note that only \Cref{theorem:policy:main:winlib,theorem:policy:main:loselibcannot,theorem:policy:main:loselibtoocons,theorem:policy:main:loselibtoolib} are consistent with the ordering of $\rho$.
  \item (\Cref{theorem:policy:main:losecontoolib}, \Cref{theorem:policy:main:winlib}): Requires that $\theta_B = \rho_B < F_A^{-1}(\frac{1}{2})$.
  \item (\Cref{theorem:policy:main:losecontoolib}, \Cref{theorem:policy:main:samepolicy,theorem:policy:main:wincon,theorem:policy:main:loseconcannot,theorem:policy:main:losecontoocons,theorem:policy:main:losecontoolib}): Requires contradictory orderings of $\rho_A$ and $\rho_B$.
  \item (\Cref{theorem:policy:main:losecontoolib}, \Cref{theorem:policy:main:loselibcannot}): Is an equilibrium exactly when $\theta_A \leq \rho_B < F_A^{-1}(\frac{1}{2}) < \frac{\rho_A + \rho_B}{2} < F_B^{-1}(\frac{1}{2}) = \rho_A$.  For example, $\theta_A = 0.1$, $F_A^{-1}(\frac{1}{2}) = 0.15$, $F_B^{-1}(\frac{1}{2}) = 0.5$, and $\rho_A = 0.5$ and $\rho_B = 0.1$.
  \item (\Cref{theorem:policy:main:losecontoolib}, \Cref{theorem:policy:main:loselibtoocons}): Is an equilibrium exactly when $\theta_A \leq \rho_B < F_A^{-1}(\frac{1}{2}) < \frac{\rho_A + \rho_B}{2} < F_B^{-1}(\frac{1}{2}) < \rho_A \leq \theta_B$.  For example, $\theta_A = 0.1$, $\theta_B = 0.7$, $F_A^{-1}(\frac{1}{2}) = 0.15$, $F_B^{-1}(\frac{1}{2}) = 0.5$, and $\rho_A = 0.6$ and $\rho_B = 0.1$.
  \item (\Cref{theorem:policy:main:losecontoolib}, \Cref{theorem:policy:main:loselibtoolib}): Requires that $\theta_B \leq \rho_A < F_B^{-1}(\frac{1}{2})$.
  \item (\Cref{theorem:policy:main:samepolicy}, \Cref{theorem:policy:main:winlib,theorem:policy:main:wincon,theorem:policy:main:loselibcannot,theorem:policy:main:loselibtoocons,theorem:policy:main:loselibtoolib,theorem:policy:main:loseconcannot,theorem:policy:main:losecontoocons,theorem:policy:main:losecontoolib}): Requires contradictory orderings of $\rho_A$ and $\rho_B$.
  \item (\Cref{theorem:policy:main:samepolicy}, \Cref{theorem:policy:main:samepolicy}): By construction, is an equilibrium exactly under $\min\{\theta_i, F^{-1}_i(\frac{1}{2})\} \leq \rho \leq \max\{\theta_i, F^{-1}_i(\frac{1}{2})\}$.
\end{enumerate} 

  Based on that analysis, the case of $\rho_A < \rho_B$ combines these cases: (\Cref{theorem:policy:main:winlib}, \Cref{theorem:policy:main:wincon}) and (\Cref{theorem:policy:main:winlib}, \Cref{theorem:policy:main:loseconcannot}) and (\Cref{theorem:policy:main:winlib}, \Cref{theorem:policy:main:losecontoocons}) and (\Cref{theorem:policy:main:winlib}, \Cref{theorem:policy:main:losecontoolib}) and (\Cref{theorem:policy:main:loselibcannot}, \Cref{theorem:policy:main:wincon}) and  (\Cref{theorem:policy:main:loselibcannot}, \Cref{theorem:policy:main:loseconcannot}) and (\Cref{theorem:policy:main:loselibcannot}, \Cref{theorem:policy:main:losecontoocons}) and (\Cref{theorem:policy:main:loselibcannot}, \Cref{theorem:policy:main:losecontoolib}) and  (\Cref{theorem:policy:main:loselibtoocons},-) and (\Cref{theorem:policy:main:loselibtoolib}, \Cref{theorem:policy:main:wincon}) and (\Cref{theorem:policy:main:loselibtoolib}, \Cref{theorem:policy:main:loseconcannot}) and (\Cref{theorem:policy:main:loselibtoolib}, \Cref{theorem:policy:main:losecontoocons}) and (\Cref{theorem:policy:main:loselibtoolib}, \Cref{theorem:policy:main:losecontoolib}).

  The case of $\rho_A > \rho_B$ combines these cases: (\Cref{theorem:policy:main:wincon}, \Cref{theorem:policy:main:winlib}), (\Cref{theorem:policy:main:wincon}, \Cref{theorem:policy:main:loselibcannot}) and  (\Cref{theorem:policy:main:wincon}, \Cref{theorem:policy:main:loselibtoocons}) and (\Cref{theorem:policy:main:wincon}, \Cref{theorem:policy:main:loselibtoolib}) and (\Cref{theorem:policy:main:loseconcannot}, \Cref{theorem:policy:main:winlib}) and  (\Cref{theorem:policy:main:loseconcannot}, \Cref{theorem:policy:main:loselibcannot}) and (\Cref{theorem:policy:main:loseconcannot}, \Cref{theorem:policy:main:loselibtoocons}) and (\Cref{theorem:policy:main:loseconcannot}, \Cref{theorem:policy:main:loselibtoolib}) and (\Cref{theorem:policy:main:losecontoocons},-) and (\Cref{theorem:policy:main:losecontoolib}, \Cref{theorem:policy:main:winlib}) and (\Cref{theorem:policy:main:losecontoolib}, \Cref{theorem:policy:main:loselibcannot}) and  (\Cref{theorem:policy:main:losecontoolib}, \Cref{theorem:policy:main:loselibtoocons}) and (\Cref{theorem:policy:main:losecontoolib}, \Cref{theorem:policy:main:loselibtoolib})

  The case of $\rho_A = \rho_B$ is exactly the case from: (\Cref{theorem:policy:main:samepolicy}, \Cref{theorem:policy:main:samepolicy}).

  The other possible combinations are not equilibria, by the case-based arguments above.
\end{appendixproof}

Moreover, by directly inspecting the conditions, one sees that for any type of arrangement of policy announcements from the characterization in \Cref{theorem:policy:simplifiedmain}, there actually is at least one specification of model primitives that support that as an equilibrium. Basically, this implies that it is not possible to further ``simplify'' the characterization of equilibrium, since all combinations of conditions presented in \Cref{theorem:policy:simplifiedmain} are indeed actually equilibria for some specification of model primitives.\footnote{In other words, it could have been possible to ``simplify'' the characterization if actually some equilibrium described by \Cref{theorem:policy:simplifiedmain} required impossible conditions on the model primitives. This issue wouldn't affect the correctness of \Cref{theorem:policy:simplifiedmain}, but just whether it is the ``simplest'' possible characterization. For example, within \Cref{theorem:policy:simplifiedmain:AlB}, there are specifications of model primitives that support the type of equilibrium arising from either choice of the condition that candidate A satisfies combined with either choice of the condition that candidate B satisfies. The same is true within \Cref{theorem:policy:simplifiedmain:AeB,theorem:policy:simplifiedmain:AgB}. The further assumption that $\theta_A \leq \theta_B$ (or: $\theta_A < \theta_B$) only eliminates one of these types of equilibrium: the type of equilibrium that involves the policy announcement in which $\theta_A = \rho_A > \rho_B = \theta_B$. That is, for every other type of arrangement of policy announcements from the above characterization, there actually is at least one specification of model primitives with $\theta_A \leq \theta_B$ (or: $\theta_A < \theta_B$) that support that type of arrangement as an equilibrium. In other words, there is only minimal simplification that would arise from assuming $\theta_A \leq \theta_B$ (or: $\theta_A < \theta_B$), namely eliminating the one type of equilibrium where $\theta_A = \rho_A > \rho_B = \theta_B$.}

\Cref{corollary:policy:exampleeqm} below provides an example of how different primitives can lead to different equilibria. \Cref{corollary:policy:exampleeqm} shows that, depending on the arrangements of model primitives, there exist equilibria in which both candidates believe they will win the election and announce their ideal policy, equilibria in which one candidate believes it will win and announces its ideal policy and the other believes it will lose, and equilibria in which both candidates believe they will lose. Overall, the wide range of equilibria in \Cref{corollary:policy:exampleeqm} shows that equilibrium with policy-motivated candidates can be quite sensitive to disagreement about the voters. With even a small amount of disagreement about the median voter, policy-motivated candidates can announce quite different policies in equilibrium.

\begin{corollaryrep} 
  \label{corollary:policy:exampleeqm} 
  Suppose candidates are policy-motivated. Let $\theta_A < \theta_B$. The following pure strategy equilibria exist under the specified conditions on $F_A$ and $F_B$.
  \begin{correqba}
    \item \label{corollary:policy:exampleeqm:bothwin} There is an equilibrium in which both candidates believe they win the election, if $\rho_A = \theta_A < F_A^{-1}(\frac{1}{2}) < \frac{\rho_A + \rho_B}{2} = \frac{\theta_A + \theta_B}{2} < F_B^{-1}(\frac{1}{2}) < \rho_B = \theta_B$.
    \item \label{corollary:policy:exampleeqm:onewins} There is an equilibrium in which one candidate believes it wins, and the other candidate believes it loses, if $\rho_A = \theta_A = F_B^{-1}(\frac{1}{2}) < F_A^{-1}(\frac{1}{2}) < \frac{\rho_A + \rho_B}{2} < \rho_B$. In this equilibrium, candidate $A$ believes it wins and the policy $\theta_A$ is enacted, while candidate $B$ believes it loses and the policy $\theta_A$ is enacted.
    \item \label{corollary:policy:exampleeqm:bothlose} There is an equilibrium in which both candidates believe they lose, if $\rho_A = F_B^{-1}(\frac{1}{2}) < \rho_B = F_A^{-1}(\frac{1}{2})$.
  \end{correqba}
\end{corollaryrep}

\begin{appendixproof}
  \Cref{corollary:policy:exampleeqm:bothwin} follows from \Cref{theorem:policy:main:winlib} for $i = A$ and \Cref{theorem:policy:main:wincon} for $i = B$.

  \Cref{corollary:policy:exampleeqm:onewins} follows from \Cref{theorem:policy:main:winlib} for $i = A$ and \Cref{theorem:policy:main:loseconcannot} for $i = B$.  

  \Cref{corollary:policy:exampleeqm:bothlose} follows from \Cref{theorem:policy:main:loselibcannot} for $i = A$ and \Cref{theorem:policy:main:loseconcannot} for $i = B$.
\end{appendixproof}

\Cref{corollary:policy:exampleeqm:bothwin} concerns an empirically plausible arrangement of model primitives where policy-motivated candidates have more extreme policy preferences than voters, with each candidate's beliefs about the voters in line (relative to the other candidate's beliefs) with its own policy preference. That is, candidate $A$ has a liberal ideal policy and believes the median voter is relatively liberal; candidate $B$ has a conservative ideal policy and believes the median voter is relatively conservative. This can be viewed as candidates being ``optimistic'' about the alignment between their own ideal policy and the voters' ideal policies.

In \Cref{corollary:policy:exampleeqm:bothwin}, both candidates announce their ideal policy, regardless of the magnitude of the difference between these ideal policies. For a numerical example, suppose that $F_A^{-1}(\frac{1}{2}) = 0.49$ and $F_B^{-1}(\frac{1}{2}) = 0.51$, so candidate $A$ believes that the median voter is slightly more liberal than believed by candidate $B$. Then it would be an equilibrium for both candidates to announce their ideal policy, as long as the average of their ideal policies is around $0.5$ (i.e., between $0.49$ and $0.51$). The full set of equilibria for this arrangement of model primitives is given in \Cref{corollary:policy:exampleeqm:allinline}. In other models with policy-motivated candidates, except with shared beliefs about the voters, similar arrangements of model primitives with candidate ideal points on opposite sides of the ``median voter'' has been paid attention to, for example in \textcite{duggan2005electoral}.

However, this is not the unique equilibrium for this arrangement of model primitives, as \Cref{corollary:policy:exampleeqm:allinline} below demonstrates. Specifically, there are also equilibria in which both candidates believe they will lose, believing that the other candidate will enact a policy not too far away from the losing candidate's ideal policy. \Cref{corollary:policy:exampleeqm:allinline} is a direct consequence of the more general \Cref{theorem:policy:simplifiedmain}, specializing to this particular arrangement of model primitives for purposes of discussion.

\begin{corollaryrep} 
  \label{corollary:policy:exampleeqm:allinline} 
  Suppose candidates are policy-motivated. Suppose that $\theta_A < F_A^{-1}(\frac{1}{2}) < F_B^{-1}(\frac{1}{2}) < \theta_B$.  Then a pure strategy equilibrium exists, and the only pure strategy equilibria are:
  \begin{correqba}
    \item \label{corollary:policy:exampleeqm:allinline:bothwin} $\rho_A = \theta_A$ and $\rho_B = \theta_B$ when $\rho_A = \theta_A < F_A^{-1}(\frac{1}{2}) < \frac{\rho_A + \rho_B}{2} = \frac{\theta_A + \theta_B}{2} < F_B^{-1}(\frac{1}{2}) < \rho_B = \theta_B$
    \item \label{corollary:policy:exampleeqm:allinline:bothlose} any $(\rho_A, \rho_B)$ that satisfy $\theta_A \leq \rho_B \leq F_A^{-1}(\frac{1}{2})  < \frac{\rho_A + \rho_B}{2} < F_B^{-1}(\frac{1}{2})  \leq \rho_A \leq \theta_B$
  \end{correqba}
\end{corollaryrep}

\begin{appendixproof}
  \Cref{corollary:policy:exampleeqm:allinline:bothwin} was established already in \Cref{corollary:policy:exampleeqm:bothwin}.

  \Cref{corollary:policy:exampleeqm:allinline:bothlose} encompasses multiple cases depending on whether the inequalities involving $\rho$ are equalities or strict inequalities:
\begin{enumerate}
  \item If $\rho_B = F_A^{-1}(\frac{1}{2})  < \frac{\rho_A + \rho_B}{2} < F_B^{-1}(\frac{1}{2})  = \rho_A$, this is an equilibrium by \Cref{theorem:policy:main:loseconcannot} for $i = A$ and \Cref{theorem:policy:main:loselibcannot} for $i = B$.
  \item If $\rho_B = F_A^{-1}(\frac{1}{2})  < \frac{\rho_A + \rho_B}{2} < F_B^{-1}(\frac{1}{2})  < \rho_A \leq \theta_B$, this is an equilibrium by \Cref{theorem:policy:main:loseconcannot} for $i = A$ and \Cref{theorem:policy:main:loselibtoocons} for $i = B$.
  \item If $\theta_A \leq \rho_B < F_A^{-1}(\frac{1}{2})  < \frac{\rho_A + \rho_B}{2} < F_B^{-1}(\frac{1}{2})  = \rho_A$, this is an equilibrium by \Cref{theorem:policy:main:losecontoolib} for $i = A$ and \Cref{theorem:policy:main:loselibcannot} for $i = B$.
  \item If $\theta_A \leq \rho_B < F_A^{-1}(\frac{1}{2})  < \frac{\rho_A + \rho_B}{2} < F_B^{-1}(\frac{1}{2})  < \rho_A \leq \theta_B$, this is an equilibrium by \Cref{theorem:policy:main:losecontoolib} for $i = A$ and \Cref{theorem:policy:main:loselibtoocons} for $i = B$.
\end{enumerate}

  The case analysis in the proof of \Cref{theorem:policy:simplifiedmain} establishes that no other equilibria can exist, since the other candidates are ruled out in this particular specification.
\end{appendixproof}

\Cref{corollary:policy:exampleeqm,corollary:policy:exampleeqm:allinline} cover the case that $\theta_A < F_A^{-1}(\frac{1}{2}) < F_B^{-1}(\frac{1}{2}) < \theta_B$. As noted above, this concerns the empirically plausible scenario where candidates believe that the median voter is relatively ``in line'' with their own ideal policies. Because \Cref{theorem:policy:simplifiedmain} fully characterizes the set of equilibria for any specification of model primitives, it is possible to consider other specifications. 

Another arrangement is $\theta_A < F_B^{-1}(\frac{1}{2}) < F_A^{-1}(\frac{1}{2}) < \theta_B$. This case corresponds to a scenario where candidates believe that the median voter is relatively ``out of line'' with their own ideal policies. This also seems empirically plausible. For example, there is evidence that people perceive their political adversaries as ``more extreme'' than they really are (e.g., \textcite{levendusky2016misperceptions,ahler2018parties}). Plausibly, this could lead the ``liberal'' candidate to believe that the median voter is ``more conservative'' than it actually is, and it could lead the ``conservative'' candidate to believe that the median voter is ``more liberal'' than it actually is. In this case, candidates could have beliefs that are actually ``out of line'' with their own ideal policies. \Cref{corollary:policy:exampleeqm:alloutline} below characterizes the equilibria in this case.

\begin{corollaryrep}
  \label{corollary:policy:exampleeqm:alloutline} 
  Suppose candidates are policy-motivated. Suppose that $\theta_A < F_B^{-1}(\frac{1}{2}) < F_A^{-1}(\frac{1}{2}) < \theta_B$.  Then a pure strategy equilibrium exists, and the only pure strategy equilibria are:
  \begin{correqba}
    \item \label{corollary:policy:exampleeqm:alloutline:samepolicy} $\rho_A = \rho_B = \rho$ that satisfy $F_B^{-1}(\frac{1}{2}) \leq \rho \leq F_A^{-1}(\frac{1}{2})$
    \item \label{corollary:policy:exampleeqm:alloutline:bothlose} any $(\rho_A, \rho_B)$ that satisfy $F_B^{-1}(\frac{1}{2})  < \frac{\rho_A + \rho_B}{2} < F_A^{-1}(\frac{1}{2})$ and $F_B^{-1}(\frac{1}{2}) \leq \rho_A \leq \theta_B$ and $\theta_A \leq \rho_B \leq F_A^{-1}(\frac{1}{2})$ and $\rho_A < \rho_B$
  \end{correqba}
\end{corollaryrep}

\begin{appendixproof}
  \Cref{corollary:policy:exampleeqm:alloutline:samepolicy} is an equilibrium by \Cref{theorem:policy:main:samepolicy} for $i = A$ and \Cref{theorem:policy:main:samepolicy} for $i = B$, using the discussion of this case in the proof of \Cref{theorem:policy:simplifiedmain}.

  \Cref{corollary:policy:exampleeqm:alloutline:bothlose} encompasses multiple cases depending on whether the inequalities involving $\rho$ are equalities or strict inequalities:
\begin{enumerate}
  \item If $\rho_A = F_B^{-1}(\frac{1}{2})  < \frac{\rho_A + \rho_B}{2} < F_A^{-1}(\frac{1}{2})  = \rho_B$, this is an equilibrium by \Cref{theorem:policy:main:loselibcannot} for $i = A$ and \Cref{theorem:policy:main:loseconcannot} for $i = B$.
  \item If $\rho_A = F_B^{-1}(\frac{1}{2})$ and $\theta_A \leq \rho_B < F_A^{-1}(\frac{1}{2})$, this is an equilibrium by \Cref{theorem:policy:main:loselibtoolib} for $i = A$ and \Cref{theorem:policy:main:loseconcannot} for $i = B$.
  \item If $F_B^{-1}(\frac{1}{2}) < \rho_A \leq \theta_B$ and $F_A^{-1}(\frac{1}{2})  = \rho_B$, this is an equilibrium by \Cref{theorem:policy:main:loselibcannot} for $i = A$ and \Cref{theorem:policy:main:losecontoocons} for $i = B$.
  \item If $F_B^{-1}(\frac{1}{2}) < \rho_A \leq \theta_B$ and $\theta_A \leq \rho_B < F_A^{-1}(\frac{1}{2})$, this is an equilibrium by \Cref{theorem:policy:main:loselibtoolib} for $i = A$ and \Cref{theorem:policy:main:losecontoocons} for $i = B$.
\end{enumerate}

  There are no other pure strategy equilibria by the same arguments as in \Cref{theorem:policy:simplifiedmain}.
\end{appendixproof}

\Cref{corollary:policy:exampleeqm:alloutline:samepolicy} roughly approximates the prediction of the ``median voter theorem,'' in the sense that the candidates make the \emph{same} policy announcement, and that policy announcement is ``in between'' the ideal policies believed by the candidates to be held by the median voter. Therefore, in this situation where candidates believe the voters are relatively ``out of line'' with their own ideal policies, the candidates \emph{can} approximate the behavior predicted by the ``median voter theorem'' in equilibrium. Also, \Cref{corollary:policy:exampleeqm:alloutline:bothlose} resembles \Cref{corollary:policy:exampleeqm:allinline:bothlose}. In this equilibrium, both candidates believe they will lose, believing that the other candidate will win and enact a policy not too far away from the losing candidate's ideal policy. Essentially, both candidates think they are ``tricking'' the other candidate into winning the election after announcing a policy that will be close to their own ideal policy.

Alternatively, if the candidates share beliefs about the preferences of voters, with one candidate having ideal policy more liberal than the median voter and the other candidate having ideal policy more conservative than the median voter, then the ``median voter theorem'' prediction holds, per \Cref{theorem:policy:sharedbeliefs} below. This result is already known in the literature in this case of shared beliefs with policy-motivated candidates (e.g., \textcite{wittman1977candidates, calvert1985robustness,duggan2005electoral}). \Cref{theorem:policy:sharedbeliefs} is presented here simply for point of reference for the other results in this paper.

\begin{corollaryrep}[Standard median voter theorem with policy-motivated candidates] 
  \label{theorem:policy:sharedbeliefs} 
  Suppose candidates are policy-motivated. Suppose that $F_A = F = F_B$ and $\theta_A < F^{-1}(\frac{1}{2}) < \theta_B$. Then the only pure strategy equilibrium is $\rho_A = F^{-1}(\frac{1}{2}) = \rho_B$.
\end{corollaryrep}

\begin{appendixproof}
  Consider $\rho_A \neq \rho_B$. 

  Consider the case $|\rho_i - F^{-1}(\frac{1}{2})| < |\rho_j - F^{-1}(\frac{1}{2})|$, so candidate $i$ wins the election. By \Cref{lemma:policy:conditions:believeswin}, for this to be an equilibrium, it must be that $\rho_i = \theta_i$. By \Cref{lemma:policy:conditions:believeslose}, for this to be an equilibrium, it must be that $\theta_i = \rho_i = F^{-1}(\frac{1}{2})$ or $\theta_j \geq \rho_i = \theta_i > F^{-1}(\frac{1}{2})$ or $\theta_j \leq \rho_i = \theta_i < F^{-1}(\frac{1}{2})$. This would require an arrangement of candidates' ideal policies that is ruled out by assumption.

  Alternatively, consider the case $|\rho_i - F^{-1}(\frac{1}{2})| = |\rho_j - F^{-1}(\frac{1}{2})|$. From \Cref{lemma:policy:conditions:differentpolicies}, it cannot be an equilibrium for candidates to announce different policies but tie the election. 

  Therefore, $\rho_A \neq \rho_B$ is inconsistent with equilibrium.

  Since a pure strategy equilibrium exists by \Cref{theorem:policy:main}, the equilibrium exists with $\rho_A = \rho_B = \rho$. Suppose that $F^{-1}(\frac{1}{2}) < \rho$. By \Cref{lemma:policy:conditions:samepolicy}, for this to be an equilibrium, it must be that $\theta_i \geq \rho$ for both $i \in \{A, B\}$. However, that is false, as $\theta_A < F^{-1}(\frac{1}{2})$. Therefore, such $\rho$ cannot be an equilibrium. Similarly, $\rho$ such that $F^{-1}(\frac{1}{2}) > \rho$ cannot be an equilibrium.

  Therefore, the equilibrium must be $\rho_A = \rho_B = F^{-1}(\frac{1}{2})$. And, indeed, this is an equilibrium by \Cref{theorem:policy:main:samepolicy} for both $i = A$ and $i = B$.
\end{appendixproof}

Therefore, as expected, when candidates ``agree'' about the median voter, the classical prediction of the ``median voter theorem'' holds (\Cref{theorem:policy:sharedbeliefs}). However, if the candidates ``disagree'' about the median voter, \emph{even slightly}, then under the arrangement of model primitives from \Cref{corollary:policy:exampleeqm:allinline}, equilibrium can involve both candidates announcing their ideal policy (\Cref{corollary:policy:exampleeqm:allinline:bothwin}), even if those ideal policies are \emph{very far apart}, or announcing a policy close to the other candidate's ideal policy (\Cref{corollary:policy:exampleeqm:allinline:bothlose}), even if those ideal policies are \emph{very far apart}. The arrangement of model primitives from \Cref{corollary:policy:exampleeqm:alloutline} allows for the \emph{possibility} that the candidates approximate the predictions of the ``median voter theorem'' even when they ``disagree'' about the median voter; but, this is not the only equilibrium in this case.

Overall, this section shows that when candidates are policy-motivated, the predictions of the spatial model of electoral competition are very sensitive to whether the candidates ``agree'' or ``disagree'' about the ideal policy of the median voter.  \Cref{section:office} showed similar results for office-motivated candidates. Collectively, this shows that the ``median voter theorem'' is fragile relative to this particular deviation from the standard setup of the spatial model of electoral competition.

\section{Equilibrium with non-point beliefs about the distribution of ideal policies of the voters}\label{section:robust}

One might ask whether the results derived in this paper are themselves robust to the conditions on beliefs. In \Cref{section:office,section:policy}, each candidate $i$ has point beliefs \emph{about the distribution} of ideal policies of the voters, given by a single distribution $F_i$ over the ideal policies. Instead, in this section, suppose that each candidate $i$ has a belief distribution $\pi_i$ \emph{over the distribution} of the ideal policies of the voters. Any particular distribution of the ideal policies $F$ is believed to be the case with probability $\pi_i(F)$, by candidate $i$. The baseline assumptions on $F$ used in \Cref{section:office,section:policy} still apply here, so candidates only consider $F$ that are atomless with everywhere strictly positive density.

Therefore, candidate $i$ believes it will win the election with probability 
\begin{equation*}W_i(\rho_A, \rho_B) = \begin{cases}
\pi_i \left(\{F: \frac{\rho_A + \rho_B}{2} > F^{-1}(\frac{1}{2})\}\right) + \frac{1}{2} \pi_i \left(\{F: \frac{\rho_A + \rho_B}{2} = F^{-1}(\frac{1}{2})\}\right) & \text{ if } \rho_i < \rho_j \\
\frac{1}{2} & \text{ if } \rho_i = \rho_j \\
\pi_i \left(\{F: \frac{\rho_A + \rho_B}{2} < F^{-1}(\frac{1}{2})\}\right) + \frac{1}{2} \pi_i \left(\{F: \frac{\rho_A + \rho_B}{2} = F^{-1}(\frac{1}{2})\}\right) & \text{ if } \rho_i > \rho_j \\
\end{cases}\end{equation*}

For any specification of $\pi$, let $\mathcal{M}(\pi) = \bigcup_{F \in \text{supp}(\pi)} F^{-1}(\frac{1}{2})$. Essentially, $\mathcal{M}(\pi)$ collects the possible ideal policies of the median voter, according to the possible distributions of ideal policies according to $\pi$.

In the following, ``non-point beliefs'' concerns a case where beliefs $\pi$ do not put probability one on a single distribution $F$. Conversely, when a candidate has point beliefs, those beliefs can be referred to by the single distribution $F$ that it puts probability one on. 

The analysis in \Cref{section:office,section:policy} concerns the case of point beliefs about the distribution of ideal policies of the voters, in which case $\mathcal{M}(\pi_A) = \{F_A^{-1}(\frac{1}{2})\}$ and $\mathcal{M}(\pi_B) = \{F_B^{-1}(\frac{1}{2})\}$ are singletons. More generally, it could be for example that $\mathcal{M}(\pi_A) = [\mathcal{M}_{A,L}, \mathcal{M}_{A,U}]$ and $\mathcal{M}(\pi_B) = [\mathcal{M}_{B,L}, \mathcal{M}_{B,U}]$, so the candidates have beliefs that imply there is a corresponding \emph{interval} containing what they believe is the ideal policy of the median voter. Of course, in the setup of this section, candidates have beliefs \emph{over} the ideal policy of the median voter. Essentially, $\mathcal{M}(\pi_A)$ and $\mathcal{M}(\pi_B)$ are the \emph{supports} of those beliefs.

As established below, most of the equilibria from \Cref{section:office,section:policy} are robust to introducing some \emph{uncertainty about the distribution of the ideal policies} of the voters. Essentially, this is because \emph{most} equilibria from \Cref{theorem:office,theorem:policy:simplifiedmain} are supported by a \emph{set} of specifications of $F_A$ and $F_B$. The notation $\ch A$ refers to the closed convex hull of $A$.

\begin{theoremrep}[Robustness in the case of office-motivated candidates]
  \label{theorem:office:robust}
  Consider the case of office-motivated candidates from \Cref{section:office}. Consider a baseline specification of point beliefs about the distribution of ideal policies of the voters, $F_A$ and $F_B$. Consider a pure strategy equilibrium $(\rho_A, \rho_B)$ from \Cref{theorem:office:AlB,theorem:office:AgB}, arising under $F_A$ and $F_B$. 
  
  \begin{thmresults}
  \item \label{theorem:office:robust:set} Consider any beliefs $\pi_A$ and $\pi_B$ such that $F_i^{-1}(\frac{1}{2}) \in \mathcal{M}(\pi_i)$ for $i = A, B$. Suppose that $\frac{\rho_A + \rho_B}{2} \notin \ch \mathcal{M}(\pi_i)$ for $i = A, B$. Then, $(\rho_A, \rho_B)$ remains a pure strategy equilibrium under beliefs $\pi_A$ and $\pi_B$.
  \item \label{theorem:office:robust:is} Then, there are non-point beliefs $\pi_A$ and $\pi_B$ such that $(\rho_A, \rho_B)$ remains a pure strategy equilibrium under those beliefs.
  \end{thmresults}
\end{theoremrep}

\begin{appendixproof}
  \Cref{theorem:office:robust:set}: 
  Because $(\rho_A, \rho_B)$ is an equilibrium under the baseline specification of point beliefs, $F_i$ for $i = 1,2$ satisfies the corresponding systems of inequalities used to characterize equilibrium in \Cref{theorem:office}, one of \Cref{theorem:office:AgB,theorem:office:AlB}.

  By the assumption on $\mathcal{M}(\pi_i)$, either $\frac{\rho_A + \rho_B}{2} > m$ for all $m \in \mathcal{M}(\pi_i)$ or $\frac{\rho_A + \rho_B}{2} < m$ for all $m \in \mathcal{M}(\pi_i)$. Therefore, if $\frac{\rho_A + \rho_B}{2} > m$ for \emph{any} $m \in \mathcal{M}(\pi_i)$, the same must be true for \emph{all} $m \in \mathcal{M}(\pi_i)$. And, if $\frac{\rho_A + \rho_B}{2} < m$ for \emph{any} $m \in \mathcal{M}(\pi_i)$, the same must be true for \emph{all} $m \in \mathcal{M}(\pi_i)$

  Consider any realization $\tilde{F}_i$ arising under the belief $\pi_i$. By the assumption on beliefs, if $\frac{\rho_A + \rho_B}{2}$ is strictly greater than (respectively, strictly less than) $F_i^{-1}(\frac{1}{2})$, it must be that $\frac{\rho_A + \rho_B}{2}$ is strictly greater than (respectively, strictly less than) $\tilde{F}_i^{-1}(\frac{1}{2})$, given that $F_i^{-1}(\frac{1}{2}) \in \mathcal{M}(\pi_i)$.

  Therefore, given any realization $\tilde{F}_i$ arising under the belief $\pi_i$ for $i = A, B$, $(\rho_A, \rho_B)$ is a pure strategy Nash equilibrium, since the system of inequalities that was satisfied for the baseline specification of point beliefs $F_i$ is also satisfied by $\tilde{F}_i$. And therefore, $(\rho_A, \rho_B)$ is a pure strategy equilibrium of the game with beliefs $\pi_A$ and $\pi_B$.

  \Cref{theorem:office:robust:is}: Consider any (non-point) beliefs satisfying the conditions in \Cref{theorem:office:robust:set}. For example, $\pi_i$ could have support exactly on distributions with medians contained in $\mathcal{M}(\pi_i)$, where $\mathcal{M}(\pi_i)$ is an interval centered at $F_i^{-1}(\frac{1}{2})$ that does not extend beyond $\frac{\rho_A + \rho_B}{2}$. This exists because the policy announcements $(\rho_A, \rho_B)$ are such that $\frac{\rho_A + \rho_B}{2} \neq F_A^{-1}(\frac{1}{2})$ and $\frac{\rho_A + \rho_B}{2} \neq F_B^{-1}(\frac{1}{2})$ under \Cref{theorem:office:AlB,theorem:office:AgB}. By \Cref{theorem:office:robust:set}, $(\rho_A, \rho_B)$ remains a pure strategy equilibrium under those beliefs.
\end{appendixproof}

\Cref{theorem:office:robust} shows that \Cref{theorem:office:AlB,theorem:office:AgB} are robust to the candidates having some uncertainty about the distribution of the ideal policies of the voters. \Cref{theorem:office:robust} does not establish robustness of \Cref{theorem:office:AeB}; but recall that equilibrium is for the case where candidates actually agree about the ideal policy of the median voter, which is not the point of the paper. 

Basically the same is also true for policy-motivated candidates.

\begin{theoremrep}[Robustness in the case of policy-motivated candidates]\label{theorem:policy:robust}
  Consider the case of policy-motivated candidates from \Cref{section:policy}. Consider a baseline specification of point beliefs about the distribution of ideal policies of the voters, $F_A$ and $F_B$. Consider a pure strategy equilibrium $(\rho_A, \rho_B)$ from \Cref{theorem:policy:simplifiedmain}, arising under $F_A$ and $F_B$.
  
  \begin{thmresults}
  \item \label{theorem:policy:robust:set} Consider any beliefs $\pi_A$ and $\pi_B$ such that $F_i^{-1}(\frac{1}{2}) \in \mathcal{M}(\pi_i)$ for $i = A, B$. Suppose that $\frac{\rho_A + \rho_B}{2} \notin \ch \mathcal{M}(\pi_i)$ for $i = A, B$. Suppose that $\rho_B \notin \ch \mathcal{M}(\pi_A)$ and $\rho_A \notin \ch \mathcal{M}(\pi_B)$. Suppose that $\theta_i \notin \ch \mathcal{M}(\pi_i)$ when it is the case that $\theta_i \neq F_i^{-1}(\frac{1}{2})$, for $i = A, B$. Then, $(\rho_A, \rho_B)$ remains a pure strategy equilibrium under beliefs $\pi_A$ and $\pi_B$.
  \item \label{theorem:policy:robust:is} Suppose that $\rho_i \neq F_j^{-1}(\frac{1}{2})$ for $i = A, B$ and $j \neq i$. Then, there are non-point beliefs $\pi_A$ and $\pi_B$ such that $(\rho_A, \rho_B)$ remains a pure strategy equilibrium under those beliefs.
  \end{thmresults}
\end{theoremrep}

\begin{appendixproof}
  \Cref{theorem:policy:robust:set}: 
  Because $(\rho_A, \rho_B)$ is an equilibrium under the baseline specification of point beliefs, $F_i$ for $i = 1,2$ satisfies one of the systems of inequalities used to characterize equilibrium in \Cref{theorem:policy:simplifiedmain}.

  Note the conditions imply that $\rho_i \neq F_j^{-1}(\frac{1}{2})$ because $\rho_i \notin \ch \mathcal{M}(\pi_j)$ and $F_j^{-1}(\frac{1}{2}) \in \mathcal{M}(\pi_j)$.

  Exactly as in the proof of \Cref{theorem:office:robust}, if $\frac{\rho_A + \rho_B}{2} > m$ for \emph{any} $m \in \mathcal{M}(\pi_i)$, the same must be true for \emph{all} $m \in \mathcal{M}(\pi_i)$. And, if $\frac{\rho_A + \rho_B}{2} < m$ for \emph{any} $m \in \mathcal{M}(\pi_i)$, the same must be true for \emph{all} $m \in \mathcal{M}(\pi_i)$

  Also, exactly as in the proof of \Cref{theorem:office:robust}, consider any realization $\tilde{F}_i$ arising under the belief $\pi_i$. By the assumption on beliefs, if $\frac{\rho_A + \rho_B}{2}$ is strictly greater than (respectively, strictly less than) $F_i^{-1}(\frac{1}{2})$, it must be that $\frac{\rho_A + \rho_B}{2}$ is strictly greater than (respectively, strictly less than) $\tilde{F}_i^{-1}(\frac{1}{2})$, given that $F_i^{-1}(\frac{1}{2}) \in \mathcal{M}(\pi_i)$.

  By similar arguments, if $\rho_i$ is strictly greater than (respectively, strictly less than) $F_j^{-1}(\frac{1}{2})$, it must be that $\rho_i$ is strictly greater than (respectively, strictly less than) $\tilde{F}_{j}^{-1}(\frac{1}{2})$.

  Also, by similar arguments, in the case that $\theta_i \neq F_i^{-1}(\frac{1}{2})$, if $\theta_i$ is strictly greater than (respectively, strictly less than) $F_i^{-1}(\frac{1}{2})$, it must be that $\theta_i$ is strictly greater than (respectively, strictly less than) $\tilde{F}_{i}^{-1}(\frac{1}{2})$.

  Therefore, given any realization $\tilde{F}_i$ arising under the belief $\pi_i$ for $i = A, B$, $(\rho_A, \rho_B)$ is a pure strategy Nash equilibrium, since the system of inequalities that was satisfied for the baseline specification of point beliefs $F_i$ is also satisfied by $\tilde{F}_i$. In checking this, note that if $\theta_i = F_i^{-1}(\frac{1}{2})$ and $\rho_j = \theta_i$, it remains true that $\min\{\theta_i, \tilde{F}_i^{-1}(\frac{1}{2})\} \leq \rho_j = \theta_i \leq \max\{\theta_i, \tilde{F}_i^{-1}(\frac{1}{2})\}$ for any $\tilde{F}_i^{-1}(\frac{1}{2})$. Therefore, the condition that $\theta_i \notin \mathcal{M}(\pi_i)$ is only used when $\theta_i \neq F_i^{-1}(\frac{1}{2})$.
  
  And therefore, $(\rho_A, \rho_B)$ is a pure strategy equilibrium of the game with beliefs $\pi_A$ and $\pi_B$.

  \Cref{theorem:policy:robust:is}: 
  Note that every equilibrium under these conditions has $\frac{\rho_A + \rho_B}{2} \neq F_i^{-1}(\frac{1}{2})$ for $i = A, B$. This is immediate except possibly for \Cref{theorem:policy:simplifiedmain:AeB}. But in that case, $\frac{\rho_A + \rho_B}{2} = \rho = \rho_A = \rho_B$, and \Cref{theorem:policy:robust:is} assumes that $\rho_j \neq F_i^{-1}(\frac{1}{2})$ for $i = A, B$ and $j \neq i$.

  Consider any (non-point) beliefs $\pi_i$ satisfying the conditions in \Cref{theorem:policy:robust:set}. For example, $\pi_i$ could have support exactly on distributions with medians contained in $\mathcal{M}(\pi_i)$, where $\mathcal{M}(\pi_i)$ is an interval centered at $F_i^{-1}(\frac{1}{2})$ that does not extend beyond $\frac{\rho_A + \rho_B}{2}$, $\rho_j$, or $\theta_i$ (in the case that $\theta_i \neq F_i^{-1}(\frac{1}{2})$). This exists because the policy announcements $(\rho_A, \rho_B)$ are such that $F_i^{-1}(\frac{1}{2})$ does not equal these other values, under the assumptions in \Cref{theorem:policy:robust:is}. By \Cref{theorem:policy:robust:set}, $(\rho_A, \rho_B)$ remains a pure strategy equilibrium under those beliefs.
\end{appendixproof}

\Cref{theorem:policy:robust} establishes robustness of most of the equilibria from \Cref{theorem:policy:simplifiedmain}. The exceptions are the equilibria where $\rho_i = F_j^{-1}(\frac{1}{2})$ for either $i = A$ or $i = B$. It is not too surprising that sort of equilibrium is not seen to be robust to a small amount of uncertainty: it concerns a case where a policy announcement directly equals one of the ideal policies of the median voter according to the baseline specification of point beliefs, which would be impacted by uncertainty. The nearby equilibria where only $\rho_i \approx F_j^{-1}(\frac{1}{2})$ are robust to a small amount of uncertainty. Exactly in that sense, we can say that even the equilibria where $\rho_i = F_j^{-1}(\frac{1}{2})$ for either $i = A$ or $i = B$ are at least ``weakly'' robust.

This section was motivated as an analysis of non-point beliefs, but it actually established something more. It showed that (most of) the equilibria from \Cref{section:office,section:policy} remain equilibria if the candidates have any belief $\pi$ within a certain set of beliefs that is characterized by \normalref{theorem:office:robust:set,theorem:policy:robust:set}. Exactly in that sense, we can say that (most of) the equilibria from \Cref{section:office,section:policy} are robust to the candidates having some \emph{ambiguity} about the distribution of ideal policies of the voters.

\section{Discussion}\label{section:discussion}

We can compare the results in this paper to other results in the literature that explore related issues about information and beliefs in spatial models of electoral competition. One existing approach allows that candidates have private information about the preferences of the voters, while maintaining the standard assumption that candidates have a common prior about the preferences of voters. In contrast, this paper relaxes the common prior assumption to allow candidates to have completely different beliefs about the preferences of voters. \textcite{Bernhardt2007} study a model in which office-motivated candidates receive private signals about the preferences of the voters, maintaining the standard assumption of a common prior. The ``median voter theorem'' essentially still happens in the setup of \textcite{Bernhardt2007}. Essentially, when there is just a bit of private information candidates must locate in equilibrium as (almost) pure strategies at the medians according to the distributions induced by their signals, which is not too far from the standard median voter theorem in case the induced distributions are not too different.\footnote{\textcite{Bernhardt2007} find that in any pure strategy equilibrium of this game, after observing any given signal, a candidate announces the ideal policy of the median of the distribution describing the location of the median voter, where this distribution is the one given by the observed signal and the opponent observing the same signal. Therefore, in particular, the candidates take the same policy position conditional on observing the same signal, although not necessarily that of the ``true'' median voter.  Unlike the results in this paper, \textcite{Bernhardt2007} show by example that a pure strategy equilibrium does not always exist. However, \textcite{Bernhardt2007} show that any mixed strategy equilibrium must be close to the pure strategy equilibrium, placing most mass at the same conditional median as a pure strategy equilibrium, as long as there is not too much private information. \textcite{bernhardt2009private} builds on this to evaluate voter welfare in response to private political polling.} Similar results have been found in similar setups, including in \textcite{calvert1985robustness,duggan2006note}. \textcite{kikuchi2016multidimensional} studies a model of vote-motivated candidates who have different beliefs about the voters (but probabilistic voting rather than Downsian voting), and essentially finds again the ``median voter theorem'' basically holds.\footnote{Specifically, \textcite{kikuchi2016multidimensional} finds that a Nash equilibrium may not exist, but if it does, it involves the candidates announcing the ideal policy of a suitably defined ``median voter.'' In the case of an approximate equilibrium, the candidates announce similar policies.}

Unlike in those setups, the results in the setup of this paper show considerably more equilibria, some of which are very far from the prediction of the median voter theorem even if the difference between the beliefs of the candidates is small.

Other papers have explored other possible sources of policy divergence in equilibrium. One possibility is candidate valence. For example, \textcite{ansolabehere2000valence,groseclose2001model,aragones2002mixed, hummel2010nature, aragones2012candidate} have results that show that candidate valence can induce different policy announcements; but, as discussed in those papers, small valence induces small gaps in the policy announcements, basically recovering the median voter theorem. Another possibility is that voters use the policy announcements of the candidates to learn about their own ideal policies. This concerns the information of the voters rather than the candidates. For example, \textcite{martinelli2001elections} has results that show that voter-learning can induce different policy announcements (when candidates have policy-motivations); but, if voters are highly informed apart from learning from candidate policy announcements, basically the median voter theorem can be recovered.

In the above papers, the ``median voter theorem'' is generally found to be relatively ``robust'' to small deviations from the standard spatial voting model setup. By contrast, this paper shows that even a small amount of disagreement among the candidates about the voters can result in a large policy gap. This shows that the ``median voter theorem'' is fragile relative to this particular deviation from the standard setup of the spatial model of electoral competition. This suggests that candidates having different beliefs about the voters could plausibly explain large policy gaps observed in real-world elections. 

\section{Declarations}

Funding: The author did not receive support from any organization for the submitted work. Competing interests: The author has no competing interests to declare that are relevant to the content of this article.

\printbibliography

\appendix
\crefalias{section}{appendix}

\section{Intermediate results for policy-motivated candidates} \label{section:intermediateresults}

\begin{lemma}
  \label{lemma:policy:conditions} 
  Suppose candidates are policy-motivated. If $(\rho_A, \rho_B)$ is a pure strategy equilibrium of policy announcements, then:

  \begin{lmaresults}
    \item \label{lemma:policy:conditions:believeswin} If either candidate believes it will win, then it must announce its ideal policy.

          In other words, if a candidate $i \in \{A, B\}$ has beliefs such that $F_i(\frac{\rho_A + \rho_B}{2}) > \frac{1}{2}$ and $\rho_i < \rho_j$ or $F_i(\frac{\rho_A + \rho_B}{2}) < \frac{1}{2}$ and $\rho_i > \rho_j$, then $\rho_i = \theta_i$.

    \item \label{lemma:policy:conditions:believeslose} If a candidate $i \in \{A, B\}$ believes it will lose, then candidate $i$ must have an ideal policy and beliefs that imply either: that it believes that it cannot change the enacted policy (because the other candidate has already announced the ideal policy of the median voter according to the beliefs of candidate $i$), or that it believes that it could win or tie the election with a different policy announcement, but only for other policy announcements that move the enacted policy away from its ideal policy.

          In other words, if a candidate $i$ has beliefs such that $F_i(\frac{\rho_A + \rho_B}{2}) < \frac{1}{2}$ and $\rho_i < \rho_j$ or $F_i(\frac{\rho_A + \rho_B}{2}) > \frac{1}{2}$ and $\rho_i > \rho_j$, then either $\rho_j = F_i^{-1}(\frac{1}{2})$; or $\rho_j > F^{-1}_i(\frac{1}{2})$ and $\theta_i \geq \rho_j$; or $\rho_j < F^{-1}_i(\frac{1}{2})$ and $\theta_i \leq \rho_j$.

    \item \label{lemma:policy:conditions:differentpolicies} If the candidates announce different policies, then neither candidate can believe the election will be a tie.

          In other words, for policy announcements $\rho_A \neq \rho_B$, it must be that $F_A(\frac{\rho_A + \rho_B}{2}) \neq \frac{1}{2}$ and $F_B(\frac{\rho_A + \rho_B}{2}) \neq \frac{1}{2}$.

    \item \label{lemma:policy:conditions:samepolicy} If the candidates announce the same policy $\rho$, $\rho$ must be weakly between each candidate's ideal policy and its belief about the median voter's ideal policy.

          In other words, for policy announcements $\rho_A = \rho_B= \rho$, for each candidate $i \in \{A, B\}$, $\rho$ must be weakly between $\theta_i$ and $F_i^{-1}(\frac{1}{2})$.
  \end{lmaresults}
\end{lemma}

\begin{proof}
Proof of \Cref{lemma:policy:conditions:believeswin}: Candidate $i$ can move its policy announcement marginally in the direction of its ideal policy, believing that it will still win since $F_i$ is assumed to have a density, and be strictly better off with the new policy announcement given strictly single-peaked preferences. 

Proof of \Cref{lemma:policy:conditions:believeslose}: Let the candidate who believes it will lose be candidate $i$, with candidate $j$ being the other candidate. There are three cases to consider, depending on the ordering of $\rho_j$ and $F_i^{-1}(\frac{1}{2})$.

If $\rho_j = F_i^{-1}(\frac{1}{2})$, or equivalently $F_i(\rho_j) = \frac{1}{2}$, then candidate $i$ believes that it cannot change the enacted policy given that candidate $j$ announces the policy $\rho_j$. If candidate $i$ deviates to also announce $\rho_j$, then the election will be tied, but $\rho_j$ will be enacted since both candidates announced it. Alternatively, if candidate $i$ deviates to any other policy, candidate $i$ believes it will continue to lose the election, in which case $\rho_j$ will be enacted. Therefore, candidate $i$ does not have a profitable deviation.

If $\rho_j > F_i^{-1}(\frac{1}{2})$, or equivalently $F_i(\rho_j) > \frac{1}{2}$, then candidate $i$ believes that it will win the election with a policy $\rho_j - \epsilon$ for small enough $\epsilon > 0$, slightly more liberal than $\rho_j$. Also, candidate $i$ believes that it will (continue to) lose the election with any policy announcement that is more conservative than $\rho_j$. And, candidate $i$ believes that it would tie the election with the policy announcement $\rho_j$. In the latter two cases, $\rho_j$ will be enacted regardless, so this cannot be a profitable deviation for candidate $i$. In the former case, candidate $i$ gets utility $u_i(\rho_j)$ under the status quo. In the case of deviating to the slightly more liberal policy announcement, candidate $i$ would get utility $u_i(\rho_j - \epsilon)$. In the case that $\theta_i < \rho_j$, then taking $\epsilon$ small enough so that $\theta_i < \rho_j - \epsilon < \rho_j$, by strictly single-peaked preferences, it would follow that $u_i(\rho_j - \epsilon) > u_i(\rho_j)$, so this would be a profitable deviation. Therefore, for this to not be a profitable deviation, it must be that $\theta_i \geq \rho_j$. Therefore, if $\theta_i < \rho_j$, candidate $i$ has a profitable deviation, and does not otherwise. 

Similarly, if $\rho_j < F_i^{-1}(\frac{1}{2})$, or equivalently $F_i(\rho_j) < \frac{1}{2}$, then candidate $i$ has a profitable deviation if $\theta_i > \rho_j$, and does not otherwise.  

Proof of \Cref{lemma:policy:conditions:differentpolicies}: Suppose candidate $i$ believes the election will result in a tie, and the candidates do not make the same policy announcement. Consider the case that $\rho_i < F_i^{-1}(\frac{1}{2})$. The case that $\rho_i > F_i^{-1}(\frac{1}{2})$ is similar. The case that $\rho_i = F_i^{-1}(\frac{1}{2})$ is ruled out, because candidate $i$ would believe it would win the election in this case unless $\rho_i = \rho_j$, which is directly ruled out.

Since candidate $i$ believes the election will result in a tie, it must be that $F_i^{-1}(\frac{1}{2}) < \rho_j$. This is because $\rho_j < \rho_i$ would imply that candidate $i$ believes that candidate $i$ will win the election, and $\rho_i < \rho_j \leq F_i^{-1}(\frac{1}{2})$ would imply that candidate $i$ believes that candidate $j$ will win the election. And $\rho_i = \rho_j$ is directly ruled out.

It cannot be that $\theta_i$ is such that the ordering $\theta_i \leq \rho_i < F_i^{-1}(\frac{1}{2}) < \rho_j$ holds, because in that case, candidate $i$ has a profitable deviation to announce a slightly more conservative policy, and believe it will win for sure. Prior to this deviation, candidate $i$'s expected utility is $\frac{1}{2} u_i(\rho_i) + \frac{1}{2} u_i(\rho_j)$. After this deviation, candidate $i$'s expected utility is $u_i(\rho_i + \epsilon)$. By strictly single-peaked preferences, and the fact that $\rho_i$ is closer to $\theta_i$, as compared to $\rho_j$, $u_i(\rho_i) > u_i(\rho_j)$. By continuity of the utility functions, for small enough $\epsilon > 0$, also $|u_i(\rho_i + \epsilon) - u_i(\rho_i)| < \frac{1}{2}(u_i(\rho_i) - u_i(\rho_j))$. Also, by strictly singled-peaked preferences, and the fact that $\rho_i$ is to closer to $\theta_i$, as compared to $\rho_i + \epsilon$, $u_i(\rho_i) > u_i(\rho_i + \epsilon)$. Therefore, $u_i(\rho_i + \epsilon) - u_i(\rho_i) > -\frac{1}{2}(u_i(\rho_i) - u_i(\rho_j))$. Equivalently, $u_i(\rho_i + \epsilon) > u_i(\rho_i) + \frac{1}{2}(u_i(\rho_j) - u_i(\rho_i)) = \frac{1}{2} u_i(\rho_i) + \frac{1}{2} u_i(\rho_j)$. Consequently, this would be a profitable deviation for candidate $i$. 

Also, it cannot be that $\theta_i \in (\rho_i, \rho_j]$, because then candidate $i$ can announce its ideal policy and thereby ensure its ideal policy is enacted, a profitable deviation. After this deviation, candidate $i$'s expected utility is $u_i(\theta_i)$, which obviously exceeds its expected utility prior to this deviation, given strictly single-peaked preferences. And it cannot be that $\theta_i > \rho_j$, because then it is a profitable deviation for candidate $i$ to also announce $\rho_j$, resulting in it being enacted for sure, thereby avoiding the possibility of less-preferred $\rho_i$ being enacted in the tie. After this deviation, candidate $i$'s expected utility is $u_i(\rho_j)$. In this arrangement, $|\rho_j - \theta_i| < |\rho_i - \theta_i|$, so by strictly single-peaked preferences, $u_i(\rho_j) > u_i(\rho_i)$, so this is indeed a profitable deviation. Therefore, in equilibrium, candidate $i$ cannot believe the election will result in a tie, when the candidates do not make the same policy announcement. 

Proof of \Cref{lemma:policy:conditions:samepolicy}: In the case that $\rho$ strictly exceeds both $\theta_i$ and $F_i^{-1}(\frac{1}{2})$, candidate $i$ believes it would win the election with a policy announcement slightly more liberal than $\rho$. By strictly single-peaked preferences, this would increase candidate $i$'s utility, in this case that $\theta_i < \rho$. Thus, this is inconsistent with equilibrium. By similar arguments, the case that $\rho$ strictly falls below both $\theta_i$ and $F_i^{-1}(\frac{1}{2})$ is also inconsistent with equilibrium.
\end{proof}

\begin{lemma}
  \label{theorem:policy:main} 
  Suppose candidates are policy-motivated. A pure strategy equilibrium exists. Policy announcements $(\rho_A, \rho_B)$ are a pure strategy equilibrium if and only if for each candidate $i \in \{A,B\}$, one of the following holds:

  \begin{thmeqbacond}
    \item \label{theorem:policy:main:winlib} $F_i^{-1}(\frac{1}{2}) < \frac{\rho_A + \rho_B}{2}$ and $\rho_i < \rho_j$ and $\rho_i = \theta_i$.  ($i$ believes it will win, with its ideal policy)
    \item \label{theorem:policy:main:wincon} $F_i^{-1}(\frac{1}{2}) > \frac{\rho_A + \rho_B}{2}$ and $\rho_i > \rho_j$ and $\rho_i = \theta_i$.  ($i$ believes it will win, with its ideal policy)
    \item \label{theorem:policy:main:loselibcannot} $F_i^{-1}(\frac{1}{2}) > \frac{\rho_A + \rho_B}{2}$ and $\rho_i < \rho_j$ and $\rho_j = F^{-1}_i(\frac{1}{2})$.   ($i$ believes it will lose, but cannot change policy)
    \item  \label{theorem:policy:main:loselibtoocons} $F_i^{-1}(\frac{1}{2}) > \frac{\rho_A + \rho_B}{2}$ and $\rho_i < \rho_j$ and $\theta_i \geq \rho_j > F^{-1}_i(\frac{1}{2})$.   ($i$ believes it will lose, but cannot improve policy)
    \item \label{theorem:policy:main:loselibtoolib} $F_i^{-1}(\frac{1}{2}) > \frac{\rho_A + \rho_B}{2}$ and $\rho_i < \rho_j$ and $\theta_i \leq \rho_j < F^{-1}_i(\frac{1}{2})$.   ($i$ believes it will lose, but cannot improve policy)
    \item \label{theorem:policy:main:loseconcannot} $F_i^{-1}(\frac{1}{2}) < \frac{\rho_A + \rho_B}{2}$ and $\rho_i > \rho_j$ and $\rho_j = F^{-1}_i(\frac{1}{2})$. ($i$ believes it will lose, but cannot change policy)
    \item \label{theorem:policy:main:losecontoocons} $F_i^{-1}(\frac{1}{2}) < \frac{\rho_A + \rho_B}{2}$ and $\rho_i > \rho_j$ and $\theta_i \geq \rho_j > F^{-1}_i(\frac{1}{2})$.   ($i$ believes it will lose, but cannot improve policy)
    \item \label{theorem:policy:main:losecontoolib}  $F_i^{-1}(\frac{1}{2}) < \frac{\rho_A + \rho_B}{2}$ and $\rho_i > \rho_j$ and $\theta_i \leq \rho_j < F^{-1}_i(\frac{1}{2})$.   ($i$ believes it will lose, but cannot improve policy)
    \item \label{theorem:policy:main:samepolicy} $\rho_A = \rho_B = \rho$ and $\rho$ is weakly between $\theta_i$ and $F_i^{-1}(\frac{1}{2})$. (candidates announce the same policy, and cannot improve policy)
  \end{thmeqbacond}
\end{lemma}

\begin{proof}

By the following logic, the claims in \Cref{lemma:policy:conditions} establish the necessity of the characterizations of the policy announcements, based on a case analysis. 

For a given candidate $i \in \{A,B\}$, any arrangement of policy announcements is such that exactly one of the following holds: (i) $F_i^{-1}(\frac{1}{2}) < \frac{\rho_A + \rho_B}{2}$ or (ii) $F_i^{-1}(\frac{1}{2}) > \frac{\rho_A + \rho_B}{2}$ or (iii) $F_i^{-1}(\frac{1}{2}) = \frac{\rho_A + \rho_B}{2}$. And exactly one of the following holds (a) $\rho_i < \rho_j$ or (b) $\rho_i > \rho_j$ or (c) $\rho_i = \rho_j$.

For any case where candidate $i$ believes it will win the election (i.e., cases i-a and ii-b), it must announce its ideal policy, by \Cref{lemma:policy:conditions:believeswin}. This establishes that, in these cases, the conditions in \Cref{theorem:policy:main:winlib,theorem:policy:main:wincon} are necessary.

For any case where candidate $i$ believes it will lose the election (i.e., cases i-b and ii-a), it must be unable to announce a different policy closer to its ideal policy and win or tie, by \Cref{lemma:policy:conditions:believeslose}. Exactly one of the following holds: (A) $\rho_j = F_i^{-1}(\frac{1}{2})$ or (B) $\rho_j > F_i^{-1}(\frac{1}{2})$ or (C) $\rho_j < F_i^{-1}(\frac{1}{2})$. In case (A), candidate $i$ believes that the policy $\rho_j$ will be enacted regardless of what candidate $i$ does; therefore, there are no necessary conditions on $\theta_i$ implied by equilibrium. This gives the conditions in \Cref{theorem:policy:main:loselibcannot,theorem:policy:main:loseconcannot}.  In case (B), candidate $i$ believes that it could win with a policy announcement just on the liberal side of $\rho_j$. Prior to any deviation, candidate $i$ believes it will lose the election and get utility $u_i(\rho_j)$. After that deviation, candidate $i$ gets utility $u_i(\rho_j - \epsilon)$ for small $\epsilon > 0$. If $\theta_i < \rho_j$, then $\rho_j - \epsilon - \theta_i = |\rho_j - \epsilon - \theta_i| < |\rho_j - \theta_i| = \rho_j - \theta_i$ for small enough $\epsilon > 0$. And hence by strictly single-peaked preference, $u_i(\rho_j - \epsilon) > u_i(\rho_j)$, making this a profitable deviation. Thus, it must be that $\theta_i \geq \rho_j$ as a necessary condition for this to be an equilibrium. This gives the conditions in \Cref{theorem:policy:main:loselibtoocons,theorem:policy:main:losecontoocons}. By similar logic, case (C) gives the conditions in \Cref{theorem:policy:main:loselibtoolib,theorem:policy:main:losecontoolib}.

The remaining cases are i-c, ii-c, iii-a, iii-b, and iii-c. In any case involving iii, candidate $i$ believes the election will be a tie. Therefore, by \Cref{lemma:policy:conditions:differentpolicies}, in equilibrium it must be that $\rho_A = \rho_B$. Therefore, iii-a and iii-b are inconsistent with equilibrium. Consequently, only cases i-c, ii-c, and iii-c are potentially consistent with equilibrium. In all cases, \Cref{lemma:policy:conditions:samepolicy} applies, which gives the conditions in \Cref{theorem:policy:main:samepolicy}.

The sufficiency of these conditions for equilibrium can be checked directly; indeed, the previous arguments already did so. A pure strategy equilibrium always exists because the policy announcements $\rho_A = F_B^{-1}(\frac{1}{2})$ and $\rho_B = F_A^{-1}(\frac{1}{2})$ is always a pure strategy equilibrium. In the case that $\rho_A = \rho_B$, this satisfies \Cref{theorem:policy:main:samepolicy} for both candidates. In the case that $\rho_A < \rho_B$, this satisfies \Cref{theorem:policy:main:loselibcannot} for candidate $A$ and \Cref{theorem:policy:main:loseconcannot} for candidate $B$. In the case that $\rho_A > \rho_B$, this satisfies \Cref{theorem:policy:main:loseconcannot} for candidate $A$ and \Cref{theorem:policy:main:loselibcannot} for candidate $B$.
\end{proof}

\end{document}